\documentclass[11pt,fleqn,a4paper]{article} 

\usepackage{amsmath,amssymb,amsthm,amsfonts} 
\usepackage[mathscr]{eucal}

\usepackage{hyperref}
\hypersetup{colorlinks, linkcolor=blue, citecolor=blue, urlcolor=blue}

\allowdisplaybreaks

\newcommand{\p}{\partial}
\newcommand{\sgn}{\mathop{\rm sgn}\nolimits}
\newcommand{\ord}{\mathop{\rm ord}\nolimits}

\newlength{\mylength}
\newcommand{\solution}{\hspace*{-\mylength}\bullet\quad}
\newcommand{\solutionRedEq}{\hspace*{-\mylength}\circ\quad}

\newtheorem{theorem}{Theorem}

\newtheorem{corollary}[theorem]{Corollary}
\newtheorem{proposition}[theorem]{Proposition}

{\theoremstyle{definition}
	
	\newtheorem{remark}[theorem]{Remark}
}

\newcommand{\todo}[1][\null]{\ensuremath{\clubsuit}}

\newcommand{\noprint}[1]{}

\begin{document}

\par\noindent {\LARGE\bf
Point symmetries, Lie reductions\\
and conservation laws of Harry Dym equation
\par}

\vspace{4mm}\par\noindent{\large
\large Serhii D. Koval
}

\vspace{5.5mm}\par\noindent{\it\small
Department of Mathematics and Statistics, Memorial University of Newfoundland,\\
St.\ John's (NL) A1C 5S7, Canada
\par}

\vspace{2mm}\par\noindent{\it\small
Department of Mathematics and Computing Science,
Saint Mary’s University,\\
923 Robie Street, Halifax, NS, B3H3C3, Canada
\par}

\vspace{2mm}\par\noindent{\it\small
Institute of Mathematics of NAS of Ukraine, 3 Tereshchenkivska Str., 01024 Kyiv, Ukraine
\par}

\vspace{4mm}\par\noindent
E-mails:
skoval@mun.ca.
	
\vspace{6mm}\par\noindent\hspace*{10mm}\parbox{140mm}{\small
Using the automorphism-based version of the algebraic method,
we derive a nice representation for the point symmetry pseudogroup of the Harry Dym equation,
which allows us to correctly classify its discrete symmetries for the first time.
We show that the Harry Dym equation admits only two independent discrete symmetries.
We also classify the subalgebras of all possible dimensions
of the maximal Lie invariance algebra of this equation.
Using the list of one-dimensional subalgebras,
we carry out Lie reductions of the Harry Dym equation
and construct large families of its exact invariant solutions.
Some of the obtained solutions are parameterized by Airy functions
and elliptic integrals.
To conclude the study, we provide a complete description
of the space of conservation laws for the Harry Dym equation.
}\par\vspace{4mm}

\vspace{3.5mm}
\par\noindent{\large\it
\hspace*{\stretch{1}}Dedicated to Professor Anatoly G. Nikitin
\\ 
\hspace*{\stretch{1}} on the occasion of his 80th birthday
\par}

\section{Introduction}

The Harry Dym equation
\begin{gather}\label{eq:HD}
u_t=u^3u_{xxx},
\end{gather}
is one of the most famous integrable partial differential equations in soliton theory.
It first appeared in the paper by Kruskal~\cite{krus1975a}
and attributed there to Harry Dym.
The equation~\eqref{eq:HD} admits a Lax pair formulation, a bi-Hamiltonian structure, B\"acklund transformations, an infinite hierarchy of commuting flows
and an infinite hierarchy of conservation laws,
see, e.g., \cite{fels2019a}.
It is also well known that this equation is reducible to the Korteweg--de Vries equation
via a differential substitution \cite[Section~9.1.4, par.~8]{poly2004A}.

From the perspective of Lie symmetry analysis, the study of point symmetries of the Harry Dym equation was initiated by Hydon in~\cite{hydo2000b},
with~\eqref{eq:HD} serving as one of the early examples of applying an automorphism-based version of the algebraic method
for finding discrete symmetries of partial differential equations.
However, the description of the discrete symmetries of~\eqref{eq:HD} in Hydon's works contains discrepancies.
Specifically, while~\cite{hydo2000A,hydo2000b} showed that the Harry Dym equation is invariant under the involution
of inverting the spatial variable
\[
(t,x,u)\mapsto\left(t,-\frac1x,\frac u{x^2}\right),
\]
this transformation was mistakenly treated as an independent discrete symmetry.
Additionally, the involution $\mathscr I':=(t,x,u)\mapsto(-t,x,-u)$, which simultaneously reverses the signs of $t$ and~$u$, was overlooked in~\cite{hydo2000A,hydo2000b}. 
These observations were noted in the recent~\cite{vinn2026a}.
A primary motivation for the present paper is to resolve these discrepancies,
determine the complete point symmetry pseudogroup $G$ of the Harry Dym equation~\eqref{eq:HD},
analyze its structure and provide the first accurate classification of the discrete elements of $G$.

To this end, we employ algebraic techniques based on a description of the automorphism group ${\rm Aut}(\mathfrak g)$
of the maximal Lie invariance algebra $\mathfrak g$
and the Iwasawa decomposition of the Levi factor of $\mathfrak g$.
We show that, after turning $G$ into a group via modifying the composition
(as in \cite{kova2023a,kova2023b,kova2024a}),
$G$ becomes isomorphic to ${\rm Aut}(\mathfrak g)$.
The latter allowed us to determine that the Harry Dym equation~\eqref{eq:HD}
admits only two independent discrete symmetries:
the involution $\mathscr I'$ of simultaneous reversing the signs of $t$ and $u$
and the involution of reversing signs of $x$ and $u$,
$\mathscr J':=(t,x,u)\mapsto(t,-x,-u)$,
see Corollary~\ref{cor:DiscreteSyms}.

Furthermore, we carry out an extended symmetry analysis of the Harry Dym equation~\eqref{eq:HD},
which places this paper 
as part of a broader program dedicated to the investigation of infinitesimal and point symmetries of various integrable systems
\cite{chap2026a,clar1989a,davi1986a,kova2023a,kova2023b,kova2024a,malt2024a,opan2017a,popo2025a,vanee2014a,vane2021a,vinn2024a,vinn2026a}.

The maximal Lie invariance algebra $\mathfrak g$ of the equation~\eqref{eq:HD}
is five-dimensional and is isomorphic to the Lie algebra ${\rm sl}(2,\mathbb R)\oplus A_{2.1}$.
We first perform a complete classification of Lie subalgebras of~$\mathfrak g$ up to the action of the
inner automorphism group ${\rm Inn}(\mathfrak g)$ or, equivalently,
up to the action of the connected component $G^\circ$ of the identity transformation
of the pseudogroup $G$.
Then, based on a full description of the group $G$,
we classify the Lie subalgebras of $\mathfrak g$ modulo the action of the entire point symmetry pseudogroup $G$.
The latter action turns out to be equivalent to the action of the automorphism group ${\rm Aut}(\mathfrak g)$ of $\mathfrak g$.
Thus, we solve two important classification problems:
we classify all subalgebras of the abstract Lie algebra ${\rm sl}(2,\mathbb R)\oplus A_{2.1}$
up to the action of its inner automorphisms, as well as up to the action of its full automorphism group.

Using the list of one-dimensional subalgebras of $\mathfrak g$,
we construct invariant ansatzes and reduce the equation~\eqref{eq:HD}
to nonlinear third-order ordinary differential equations.
This allowed us to construct large families of parametric solutions of~\eqref{eq:HD},
some of which involve Airy functions and elliptic integrals.

Finally, we revisit conservation laws for the Harry Dym equation~\eqref{eq:HD}.
It is well known that the space of conservation laws of~\eqref{eq:HD} is infinite-dimensional
and it contains an infinite hierarchy generated by the action of the nonlocal recursion operator.
Low-order conservation laws of~\eqref{eq:HD} are also known and appear, for example, in~\cite{popo2010a}.
Nevertheless, a complete and exhaustive description of the conservation laws of~\eqref{eq:HD} has been missing from the literature.
We rigorously prove that this space consists of the infinite hierarchy generated by the recursion operator
together with the conservation laws whose characteristics have order zero,
thereby providing a complete description of the conservation laws of~\eqref{eq:HD}.

The structure of this paper is as follows.
In Section~\ref{sec:MLIA}, we present the maximal Lie invariance algebra $\mathfrak g$
of the Harry Dym equation~\eqref{eq:HD},
study its structure and the structure of its automorphism group ${\rm Aut}(\mathfrak g)$.
Using the automorphism-based version of the algebraic method
and the description of ${\rm Aut}(\mathfrak g)$,
we compute the point symmetry pseudogroup $G$ of~\eqref{eq:HD},
analyze its structure and classify its discrete elements.
Section~\ref{sec:subalgebras} is devoted to classification of subalgebras
of $\mathfrak g$ of all possible dimensions
modulo the action of the identity component $G^\circ$ of $G$
as well as modulo the action of $G$.
Using the list of $G$-inequivalent one-dimensional subalgebras of $\mathfrak g$,
we carry out Lie reductions of~\eqref{eq:HD} to ordinary differential equations
in Section~\ref{sec:Reductions},
and thus construct large families of exact invariant solutions of~\eqref{eq:HD}.
In Section~\ref{sec:ConsLaws}, after recalling basic results on conservation laws,
we revisit the bi-Hamiltonian structure of the Harry Dym equation,
its recursion operator and provide a complete description of
conservation laws characteristics of~\eqref{eq:HD}.
The results of this study and possible avenues for future research
are discussed in Section~\ref{sec:Conclusion}.

For readers' convenience,
the constructed exact solutions of the Harry Dym equation~\eqref{eq:HD}
are marked by the bullet symbol~$\bullet$\,
and the constructed exact solutions of the reduced systems of~\eqref{eq:HD}
are marked by the circle symbol~$\circ$\,.

\section{Lie invariance algebra
\\ and its automorphism group}\label{sec:MLIA}

The maximal Lie invariance algebra $\mathfrak g$ of the Harry Dym equation~\eqref{eq:HD} is well known,
see, e.g., \cite[Example~11.6]{hydo2000A} or \cite[Section~4]{hydo2000b}.
We recomputed this algebra using package {\sf DESOLV}~\cite{carm2000a} for the computer algebra system {\sf Maple}.
For the purposes of studying the structure of $\mathfrak g$, its automorphism group ${\rm Aut}(\mathfrak g)$
and subsequently the pseudogroup of point symmetries $G$ of \eqref{eq:HD},
we choose the following vector fields as a basis of $\mathfrak g$:
\begin{gather}\label{eq:LieInvAlgebra}
\begin{split}
&\mathcal P^x:=\p_x,\quad
\mathcal D^x:=-2x\p_x-2u\p_u,\quad
\mathcal K:=-x^2\p_x-2xu\p_u,
\\
&\mathcal P^t:=\p_t,\quad
\mathcal D^t:=t\p_t-\tfrac13u\p_u.
\end{split}
\end{gather}
While the choice of signs and coefficients in the representations for $\mathcal D^x$ and $\mathcal K$ may at first glance seem unnatural,
its strength will play a significant role later.

Up to the skew-symmetry of the Lie bracket of vector fields,
the nonzero commutation relations between the basis elements~\eqref{eq:LieInvAlgebra}
of $\mathfrak g$ are exhausted by
\begin{gather*}
[\mathcal D^x,\mathcal P^x]=2\mathcal P^x,\quad
[\mathcal D^x,\mathcal K]  =-2\mathcal K,\quad
[\mathcal P^x,\mathcal K]  =\mathcal D^x,
\\
[\mathcal P^t,\mathcal D^t]=\mathcal P^t.
\end{gather*}
The algebra $\mathfrak g$ is nonsolvable.
Its Levi decomposition is given by $\mathfrak g=\mathfrak f\oplus\mathfrak r$,
where the radical $\mathfrak r$ is spanned by the vector fields $\mathcal P^t$ and $\mathcal D^t$.
The Levi factor $\mathfrak f=\langle\mathcal P^x,\mathcal D^x,\mathcal K\rangle$ 
is isomorphic to the simple Lie algebra ${\rm sl}(2,\mathbb R)$ via
the linearly extended correspondence $(\mathcal P^x,\mathcal D^x,\mathcal K^x)\to(e,h,f)$,
\footnote{Here $(e,h,f)$ denotes the Chevalley basis of ${\rm sl}(2,\mathbb R)$:
$[h,e]=2e$, $[h,f]=2f$ and $[e,f]=h$.}
and the radical $\mathfrak r=\langle\mathcal P^t,\mathcal D^t\rangle$
is isomorphic to the real two-dimensional nonabelian Lie algebra $A_{2.1}$, see, e.g., \cite{popo2003a}.
The representation of the Levi factor $\mathfrak f$ on the radical~$\mathfrak r$ is trivial.
Hence, the entire algebra $\mathfrak g$ is a decomposable five-dimensional Lie algebra,
and it is isomorphic to the Lie algebra ${\rm sl}(2,\mathbb R)\oplus A_{2.1}$.

Another convenient basis of $\mathfrak g$ which stems from the Iwasawa decomposition of the Lie group ${\rm SL}(2,\mathbb R)$
is the tuple $(\mathcal Q^-,\mathcal D^x,\mathcal P^x,\mathcal D^t,\mathcal P^t)$,
where $\mathcal Q^\pm:=\mathcal P^x\pm\mathcal K$.
This basis will be useful in the course of studying connected components of 
the pseudogroup $G$ of point symmetries of~\eqref{eq:HD}.

To present the automorphism group ${\rm Aut}(\mathfrak g)$ of the Lie algebra $\mathfrak g$,
we recall the notion of a {\it megaideal} of a Lie algebra.
A megaideal $\mathfrak m$ (also known as {\it fully characteristic ideal} in \cite[Exercise~14.1.1]{hilg2012A})
is a subspace of $\mathfrak g$ that is stable under all automorphisms of $\mathfrak g$,
that is, $\mathfrak T\mathfrak m\subseteq\mathfrak m$ for all $\mathfrak T\in{\rm Aut}(\mathfrak g)$, \cite{popo2003a}.
The benefit of this notion is that many structural elements of a Lie algebra $\mathfrak g$,
such as elements of the ascending and descending central series, derived series, 
radical, nilradical and their derivatives are megaideals.

In the case of the Lie invariance algebra $\mathfrak g$ of the Harry Dym equation~\eqref{eq:HD},
the radical $\mathfrak r$, its derivative $\mathfrak r'=\langle\mathcal P^t\rangle$
and the Levi factor $\mathfrak f$, which coincides with $\mathfrak g''$,
are megaideals of $\mathfrak g$.
This in particular implies that the group ${\rm Aut}(\mathfrak g)$ is the direct product of its subgroups,
\[
{\rm Aut}(\mathfrak g)={\rm Aut}(\mathfrak f)\times{\rm Aut}(\mathfrak r),
\]
where ${\rm Aut}(\mathfrak f)$ and ${\rm Aut}(\mathfrak r)$ are the automorphism groups
of the Levi factor $\mathfrak f$ and the radical $\mathfrak r$ of~$\mathfrak g$, respectively.

It is well known that the automorphism group of the Lie algebra ${\rm sl}(2,\mathbb R)$
is isomorphic to the projective general linear group ${\rm PGL}(2,\mathbb R):={\rm GL}(2,\mathbb R)/\{\lambda{\rm Id}\}$,
see, e.g., \cite[Proposition~D.40, p.498]{fult1991a}.%
\footnote{
To be precise, \cite[Proposition~D.40, p.498]{fult1991a} treats complex case.
Since the result holds over $\mathbb{C}$, every automorphism arises from conjugation by an invertible complex matrix.
It is then straightforward to verify that a complex matrix induces a real automorphism
if and only if it is real up to a scalar multiple.
See also~\cite{mura1952a}.
}
More specifically, in the defining (two-dimensional) representation of ${\rm sl}(2,\mathbb R)$ by traceless two-by-two matrices,
any automorphism of ${\rm sl}(2,\mathbb R)$ can be realized as a conjugation by matrices from ${\rm GL}(2,\mathbb R)$.
Another nice representation for automorphisms of ${\rm sl}(2,\mathbb R)$ is coming from 
the same conjugation action, but now the matrices $A\in{\rm GL}(2,\mathbb R)$
can be normalized by $|\det A|$.
This essentially establishes the isomorphism
${\rm PGL}(2,\mathbb R)\simeq{\rm PSL}^\pm(2,\mathbb R):={\rm SL}^{\pm}(2,\mathbb R)/\{\pm{\rm Id}\}$.
Recall that ${\rm SL^\pm}(2,\mathbb R):=\{A\in{\rm GL}(2,\mathbb R)\mid\det A=\pm1\}$.

Hence, in the basis $(\mathcal P^x,\mathcal D^x,\mathcal K)$ of $\mathfrak f$,
an automorphism $\mathsf F\in{\rm Aut}(\mathfrak f)$ is represented by the matrix
\begin{gather}\label{eq:AutPartF}
\mathsf F:=\frac1\Delta\begin{pmatrix}
\alpha^2      & -2\alpha\beta            & -\beta^2   \\
-\alpha\gamma & \alpha\delta+\beta\gamma & \beta\delta\\
-\gamma^2     & 2\gamma\delta            & \delta^2
\end{pmatrix},
\end{gather}
where $\alpha$, $\beta$, $\gamma$ and $\delta$ are arbitrary real numbers satisfying $\alpha\gamma-\beta\delta=\pm1$,
and $\Delta:=\alpha\gamma-\beta\delta$.
Note that the representation~\eqref{eq:AutPartF} 
is the standard representation of ${\rm GL}(2,\mathbb R)$ on ${\rm sl}(2,\mathbb R)$ via the conjugation action.

Fixing basis $(\mathcal P^t,\mathcal D^t)$ of the radical $\mathfrak r$ of $\mathfrak g$,
the matrix representation of an automorphism $\mathsf R\in{\rm Aut}(\mathfrak r)$ in that basis is as follows:
\begin{gather}\label{eq:AutPartR}
\mathsf R:=\begin{pmatrix}
\nu  & \lambda\\
 0   & 1
\end{pmatrix},
\end{gather}
where $\lambda$ and $\nu$ are arbitrary real numbers with $\nu\ne0$.
The group $\mathrm{Aut}(\mathfrak{r})$ is isomorphic to the Lie group ${\rm A}(1,\mathbb R):=\mathbb R^\times\ltimes\mathbb R$,
where $\mathbb R^\times:=\mathbb R\setminus\{0\}$.
The group operation in $\mathrm A(1,\mathbb R)$ is defined by
\[
(\nu_1,\lambda_1)(\nu_2,\lambda_2)=(\nu_1\nu_2,\nu_1\lambda_2+\lambda_1)
\]
for any $(\nu_1,\lambda_1),(\nu_2,\lambda_2)\in\mathrm A_1(\mathbb R)$.
We refer to $\mathrm A_1(\mathbb R)$ as the \emph{affine rank-one group},
since it is precisely the group of affine transformations of the real line,
$\mathrm A_1(\mathbb R)={\rm GL}(1,\mathbb R)\ltimes\mathbb R$,
where ${\rm GL}(1,\mathbb R)=\mathbb R^\times$.

Therefore, any automorphism $\mathsf A\in{\rm Aut}(\mathfrak g)$ of the Lie invariance algebra $\mathfrak g$,
in the basis $(\mathcal P^x,\mathcal D^x,\mathcal K,\mathcal P^t,\mathcal D^t)$ of $\mathfrak g$,
of the Harry Dym equation is a block-diagonal matrix with the components of the form \eqref{eq:AutPartF} and \eqref{eq:AutPartR},
\begin{gather}\label{eq:AutHDalgebra}
\mathsf A=\mathsf F\oplus\mathsf R
=\frac1\Delta\begin{pmatrix}
\alpha^2      & -2\alpha\beta            & -\beta^2   \\
-\alpha\gamma & \alpha\delta+\beta\gamma & \beta\delta\\
-\gamma^2     & 2\gamma\delta            & \delta^2
\end{pmatrix}\oplus\begin{pmatrix}
\nu  & \lambda\\
 0   & 1
\end{pmatrix}.
\end{gather}

The group ${\rm PSL}^{\pm}(2,\mathbb R)$ has two connected components:
\[
{\rm PSL}^{\pm}(2,\mathbb R)={\rm PSL}(2,\mathbb R)\bigcup\tau{\rm PSL}(2,\mathbb R),
\]
where $\tau:=\{\pm{\rm diag}(1,-1)\}\in{\rm PSL}^{\pm}(2,\mathbb R)$.
We also have that $\tau^2=\{\pm{\rm Id}\}$, hence $\tau$ has order two.
The element $\tau$ represents the unique (up to composing with elements from ${\rm PSL}(2,\mathbb R)$)
outer automorphism of ${\rm sl}(2,\mathbb R)$,
which is realized via the conjugation by the diagonal matrix ${\rm diag}(1,-1)$.

Therefore, the group of outer automorphisms ${\rm Aut}\big({\rm sl}(2,\mathbb R)\big)/{\rm Aut}\big({\rm sl}(2,\mathbb R)\big)^\circ$
of ${\rm sl}(2,\mathbb R)$, where ${\rm Aut}\big({\rm sl}(2,\mathbb R)\big)^\circ\simeq{\rm PSL}(2,\mathbb R)$
denotes the connected component of the identity automorphism,
is isomorphic to $\mathbb Z_2$,
and is generated by the automorphism arising from conjugation by the matrix ${\rm diag}(1,-1)$.

The group ${\rm A}(1,\mathbb R)$ has two connected components:
\[
{\rm A}(1,\mathbb R)=(\mathbb R_{>0}\ltimes\mathbb R)\bigcup\sigma(\mathbb R_{>0}\ltimes\mathbb R),
\]
where $\sigma:=(-1,0)\in{\rm A}(1,\mathbb R)$.
Note that $\sigma^2=(1,0)$, which is the identity in the group ${\rm A}(1,\mathbb R)$,
so $\sigma$ is an order-two element.
Furthermore, $\sigma$ represents the unique
(up to composing with automorphisms from the identity component)
outer automorphism of the radical $\mathfrak r$ of $\mathfrak g$.
Therefore, the group of outer automorphisms ${\rm Aut}(A_{2.1})/{\rm Aut}(A_{2.1})^\circ\simeq\mathbb Z_2$.

Overall, since ${\rm Aut}(\mathfrak g)$ is isomorphic to ${\rm Aut}({\rm sl}(2,\mathbb R))\times {\rm Aut}(A_{2.1})$,
the group of outer automorphisms ${\rm Aut}(\mathfrak g)/{\rm Aut}(\mathfrak g)^\circ$ is isomorphic
to the Klein four-group $\mathbb Z_2^2$.

\begin{remark}
It was Hydon's observation~\cite{hydo2000b} that only outer automorphisms of the Lie invariance algebra $\mathfrak g$ yield the discrete symmetries 
of the differential equation under study.
Hence, the structure of the automorphism group ${\rm Aut}(\mathfrak g)$,
where $\mathfrak g$ is the span of~\eqref{eq:LieInvAlgebra},
suggests that there cannot be more than two independent discrete symmetries
of the Harry Dym equation~\eqref{eq:HD}.
This implies that the classification of discrete symmetries in the recent \cite[Theorem~3]{hari2026a} is incorrect.
\end{remark}

\section{Point symmetry pseudogroup}

\begin{theorem}\label{thm:PSG_HD}
The point-symmetry pseudogroup $G$ of the Harry Dym equation~\eqref{eq:HD}
consists of point transformations of the form
\begin{gather}\label{eq:HDPSG}
\tilde t=\nu^3 t+\lambda,
\quad
\tilde x=\frac{\alpha x+\beta}{\gamma x+\delta},
\quad
\tilde u=\frac{\Delta}{\nu(\gamma x+\delta)^2}u,
\end{gather}
where $\alpha$, $\beta$, $\gamma$, $\delta$, $\nu$, $\lambda$
are arbitrary real parameters with $\Delta:=\alpha\delta-\beta\gamma=\pm1$ and $\nu\ne0$.
\end{theorem}

\begin{proof}
We use Hydon's automorphism-based version of the algebraic method to find the group~$G$, see \cite{hydo2000A,hydo2000b}.
Consider the most general form of the point transformation $\Phi$ acting on the space
of independent and dependent variables $\mathbb R^2_{t,x}\times\mathbb R_u$:
\begin{gather*}
\Phi\colon\quad
(\tilde t,\tilde x,\tilde u)=(T,X,U)(t,x,u)
\end{gather*}
with the nonzero Jacobian, $|\p(T,X,U)/\p(t,x,u)|\ne0$.
If $\Phi$ is a point symmetry of the Harry Dym equation~\eqref{eq:HD},
then the push-forward $\Phi_*$ is an automorphism of the Lie invariance algebra~$\mathfrak g$,
$\Phi_*\in{\rm Aut}(\mathfrak g)$.
The representation of automorphisms via \eqref{eq:AutHDalgebra} yields
\begin{gather*}
\Phi_*(\mathcal P^x)=\Delta^{-1}\big(\alpha^2\mathcal P^x-\alpha\gamma\mathcal D^x-\gamma^2\mathcal K\big),
\\
\Phi_*(\mathcal D^x)=\Delta^{-1}\big(-2\alpha\beta\mathcal P^x+(\alpha\delta+\beta\gamma)\mathcal D^x+2\gamma\delta\mathcal K\big),
\\
\Phi_*(\mathcal K)=\Delta^{-1}\big(-\beta^2\mathcal P^x+\beta\delta\mathcal D^x+\delta^2\mathcal K\big),
\\[0.5ex]
\Phi_*(\mathcal P^t)=\nu\mathcal P^t,\quad
\Phi_*(\mathcal D^t)=\lambda\mathcal P^t+\mathcal D^t.
\end{gather*}
This leads to the system of differential equations on the components of $\Phi$:
\begin{subequations}
\begin{gather}\label{eq:PSGcompT}
T_t=\nu,\quad
tT_t=T+\lambda,\quad
T_x=T_u=0,
\\[1ex] \label{eq:PSGcompX}
\begin{split}
&X_t=X_u=0,\quad 
X_x=\Delta^{-1}(\alpha^2+2\alpha\gamma X+\gamma^2X^2),\\
&xX_x=\Delta^{-1}(\alpha\beta+(\alpha\delta+\beta\gamma)X+\gamma\delta X^2),\\
&x^2X_x=\Delta^{-1}(\beta^2+2\beta\delta X+\delta^2X^2),
\end{split}
\\[1ex] \label{eq:PSGcompU}
\begin{split}
&U_t=0,\quad
uU_u=U,\quad
U_x=2\gamma\Delta^{-1}(\alpha+\gamma X)U,
\\
&xU_x+uU_u=\Delta^{-1}\big((\alpha\delta+\beta\gamma)+2\gamma\delta X\big)U,
\\
&x^2U_x+2xuU_u=2\Delta^{-1}(\beta\delta+\delta^2X)U.
\end{split}
\end{gather}
\end{subequations}

The system~\eqref{eq:PSGcompT} can be integrated immediately to give $T = \nu t - \lambda$.

For the system~\eqref{eq:PSGcompX}, observe that its second, third, and fourth equations can be rewritten as
\[
X_x=\Delta^{-1}(\alpha+\gamma X)^2,
\quad
xX_x=\Delta^{-1}(\alpha+\gamma X)(\beta+\delta X),
\quad
x^2X_x=\Delta^{-1}(\beta+\delta X)^2,
\]
respectively.
This yields $x=(\delta X+\beta)/(\gamma X+\alpha)$,
which can be inverted:
\[
X=\frac{\alpha x-\beta}{-\gamma x+\delta}\quad\mbox{with}\quad
\alpha\delta-\beta\gamma=\pm1.
\]
Substituting this explicit expression for $X$ into the system~\eqref{eq:PSGcompU} allows us to find $U$:
\[
U=\frac{\mu u}{(\gamma x-\delta)^2}.
\]

By this, we essentially exhaust all constraints that can be derived by the algebraic method;
hence we now should proceed with the direct method.
We express the Harry Dym equation~\eqref{eq:HD} in the new variables $\tilde u_{\tilde t}=\tilde u^3\tilde u_{\tilde x\tilde x\tilde x}$,
and use the chain rule to rewrite the derivatives of $\tilde u$ with respect to the tilded variables in terms of derivatives of $u$ with respect to the original variables:
\[
\tilde u_{\tilde t}=\frac{\mu}{\nu(\gamma x-\delta)^2}u_t,\quad
\tilde u_{\tilde x\tilde x\tilde x}=\frac{\mu(\gamma x-\delta)^4}{\Delta^3}u_{xxx}.
\]
Substituting these expressions into the transformed equation leads to the algebraic condition $\mu = \nu^{-1/3}\Delta$.
The assertion of the theorem then follows by relabeling the arbitrary parameters according to the rule
$(\nu,\lambda,\alpha,\beta,\gamma,\delta)\mapsto(\nu^3,-\lambda,\alpha,-\beta,-\gamma,\delta)$.
\end{proof}

Strictly speaking, $G$ is a pseudogroup rather than a group.
One reason for this is the presence of linear-fractional transformations with respect to $x$,
which form an inverse monoid rather than a group (see~\cite{laws1998a}).
Another reason is that the domain of definition of a transformation $\Phi\in G$
can be taken as any open subset contained within its maximal natural domain.
To analyze the structure of $G$, it is helpful to properly interpret the transformations~\eqref{eq:HDPSG}
and their composition.
For this purpose, we adopt the concept of modified transformation composition associated with the linear-fractional part of the transformations
following \cite{kova2023a,kova2023b,kova2024a}.

For a transformation $\Phi$ of the form~\eqref{eq:HDPSG}, its maximal natural domain of definition
is the complement of the set $M_{\gamma\delta}:=\{(t,x,u)\in\mathbb{R}^3\mid\gamma x+\delta=0\}$
in $\mathbb R^3_{t,x,u}$.
Recall that $\gamma$ and $\delta$ are not simultaneously zero, so $M_{\gamma\delta}$ is
the hyperplane defined by $x=-\delta/\gamma$ in $\mathbb R^3_{t,x,u}$ when $\gamma\neq0$,
and $M_{\gamma\delta}=\varnothing$ otherwise.

Recall that the domain of the standard composition $\Phi_1\circ\Phi_2:=\tilde{\Phi}$
is defined as the preimage of the domain of $\Phi_1$ under $\Phi_2$, namely
$\mathrm{dom}\,\tilde{\Phi}=\Phi_2^{-1}(\mathrm{dom}\,\Phi_1)$.
When $\Phi_1$ and $\Phi_2$ are of the form~\eqref{eq:HDPSG},
the domain of their composition is precisely
\[
\mathrm{dom}\,\tilde{\Phi} = \mathbb{R}^3_{t,x,u} \setminus (M_{\gamma_2\delta_2} \cup M_{\tilde{\gamma}\tilde{\delta}}),
\]
where $\tilde{\gamma}=\gamma_1\alpha_2+\delta_1\gamma_2$ and $\tilde{\delta}=\gamma_1\beta_2+\delta_1\delta_2$.
As the \emph{modified composition} $\Phi_1\circ^{\rm m}\Phi_2$,
we take the continuous extension of $\Phi_1\circ\Phi_2$ to the set
\[
\mathrm{dom}^{\rm m}\tilde{\Phi}:=\mathbb R^3_{t,x,u}\setminus M_{\tilde{\gamma}\tilde{\delta}},
\]
so that $\mathrm{dom}(\Phi_1 \circ^{\mathrm{m}} \Phi_2) = \mathrm{dom}^{\rm m}\tilde{\Phi}$.
In other words, $\Phi_1\circ^{\rm m}\Phi_2$ is defined to be the transformation of the form~\eqref{eq:HDPSG}
with the parameters of $\Phi_1\circ\Phi_2$ over its natural domain.
Notice that this redefines $\Phi_1\circ\Phi_2$ on the set
$\mathbb R^3_{t,x,u} \cap M_{\gamma_2\delta_2}$ whenever $\gamma_1\gamma_2 \neq 0$;
otherwise, $\mathrm{dom}^{\rm m}\tilde{\Phi}=\mathrm{dom}\,\tilde{\Phi}$ and the extension is trivial.

Analogously, if $\Phi_1,\Phi_2\in G$ are defined on open subsets of their respective maximal domains,
their composition domain can be extended in a natural way (see, e.g., \cite[p.~7]{kova2024a}),
although we will not discuss these technical details here.

Ultimately, by considering transformations of the form~\eqref{eq:HDPSG} on their maximal natural domains
equipped with the modified composition $\circ^{\mathrm{m}}$,
the pseudogroup $G$ can be naturally equipped with a Lie group structure.
This allows us to subsequently leverage all available Lie-theoretic tools.

We now proceed with analyzing the structure of the group $G$.
The group $G$ splits as the direct product of its normal subgroup $F$ and $R$,
where $F$ and $R$ are constituted by the transformations~\eqref{eq:HDPSG}
singled out by the constraints $\nu=1$, $\lambda=0$
and $\alpha=\delta=1$, $\beta=\gamma=0$, respectively.

The group $R$ is merely a realization of the group ${\rm A}_1(\mathbb R)$ as affine transformations of $\mathbb R_t$,
so $R\simeq {\rm A}_1(\mathbb R)$.

\begin{proposition}
The group $F$ is isomorphic to ${\rm PSL}^{\pm}(2,\mathbb R)$.
\end{proposition}

\begin{proof}
It is convenient to explicitly write down the form of the transformations constituting $F$:
\begin{gather}\label{eq:TransformationF}
\quad
\tilde t=t,
\quad
\tilde x=\frac{\alpha x+\beta}{\gamma x+\delta},
\quad
\tilde u=\frac{\Delta}{(\gamma x+\delta)^2}u.
\end{gather}
Recall that parameters $(\alpha,\beta,\gamma,\delta)$ and $(\alpha',\beta',\gamma',\delta')$
define the same linear fractional transformation if and only if they are proportional,
$(\alpha,\beta,\gamma,\delta)=\lambda(\alpha',\beta',\gamma',\delta')$.
Since we have $\Delta=\alpha\delta-\beta\gamma=\pm1$, we have that $\lambda=\pm1$.
Therefore, the map
\begin{gather*}
\phi\colon
\pm(\alpha,\beta,\gamma,\delta)\mapsto
\begin{pmatrix}
\alpha & \beta\\
\gamma & \delta
\end{pmatrix}\{\pm\mathsf I_2\},
\end{gather*}
yields the isomorphism $\phi\colon F\to{\rm PSL}^\pm(2,\mathbb R)$.
\end{proof}

Therefore, the group $G$ is isomorphic (as a Lie group) to the direct product
${\rm PSL}^\pm(2,\mathbb R)\times{\rm A}(1,\mathbb R)$.
In particular, we have that $G$ is isomorphic to ${\rm Aut}(\mathfrak g)$.

The transformations from the one-parameter subgroups of~$G$ that are generated by the basis elements of~$\mathfrak g$
given in~\eqref{eq:LieInvAlgebra} are of the following form:
\[\arraycolsep=2ex
\begin{array}{llll}
\mathscr P^x(\epsilon)\colon    & \tilde t=t,  & \tilde x=x+\epsilon,              &\tilde u=u,\\[.6ex]
\mathscr D^x(\epsilon)\colon    & \tilde t=t,  & \tilde x={\rm e}^{-2\epsilon }x,  &\tilde u={\rm e}^{-2\epsilon}u,\\
\mathscr K(\epsilon)  \colon    & \tilde t=t,  & \tilde x=\dfrac x{1+\epsilon x} ,    &\tilde u=\dfrac{u}{(1+\epsilon x)^2},\\[1ex]
\mathscr P^t(\epsilon)\colon    & \tilde t=t+\epsilon,   & \tilde x=x,      & \tilde u=u,\\[1ex]
\mathscr D^t(\epsilon)\colon    & \tilde t={\rm e}^{\epsilon }t,         & \tilde x=x,               & \tilde u={\rm e}^{-\epsilon/3} u,
\end{array}
\]
where $\epsilon$ is a group parameter.
We present these transformations for completeness, as they will be helpful when classifying the subalgebras of~$\mathfrak g$,
although they are not directly used in analyzing the structure of~$G$.

The discussion in Section~\ref{sec:MLIA} and the isomorphism 
\[
G\simeq{\rm PSL}^\pm(2,\mathbb R)\times{\rm A}(1,\mathbb R)
\]
yields the description of the discrete symmetries of the equation~\eqref{eq:HD}.

\begin{corollary}\label{cor:DiscreteSyms}
A complete list of discrete point symmetry transformations of the Harry Dym equation~\eqref{eq:HD}
that are independent up to composing with each other and with continuous point symmetry transformations of this equation
is exhausted by two involutions $\mathscr I'$ and $\mathscr J'$:
\begin{gather*}
\mathscr I':=(t,x,u)\mapsto(-t,x,-u),
\quad
\mathscr J':=(t,x,u)\mapsto(t,-x,-u).
\end{gather*}
Thus, the factor group of the point symmetry pseudogroup~$G$
with respect to its identity component~$G^\circ$ is isomorphic to
the Klein four-group~$\mathbb Z_2^2$.
\end{corollary}

\begin{proof}
The generators of the subgroup of discrete elements of $G$
are preimages of the order-two elements $\tau:=\{\pm{\rm diag}(1,-1)\}\in{\rm PSL}^{\pm}(2,\mathbb R)$
and $\sigma:=(-1,0)\in\mathbb R^\times\ltimes\mathbb R$
under the established isomorphism $G\simeq{\rm PSL}^\pm(2,\mathbb R)\times{\rm A}(1,\mathbb R)$.
\end{proof}

We recall now the Iwasawa decomposition of the Lie algebra ${\rm sl}(2,\mathbb R)$
but in the realization of this algebra by the Levi factor $\mathfrak f$ of $\mathfrak g$:
\[
\mathfrak f=\mathfrak k\dotplus\mathfrak a\dotplus\mathfrak n,
\]
where $\mathfrak k=\langle\mathcal Q^-\rangle$ is the compact part, $\mathcal Q^-:=\mathcal P^x-\mathcal K$,
$\mathfrak a=\langle\mathcal D^x\rangle$ is the abelian part
and $\mathfrak n:=\langle\mathcal P^x\rangle$ is the nilpotent part,
$\dotplus$ denotes the direct sum of vector spaces.
Consider the one-parameter subgroup generated by the vector field $\mathcal Q^-=\mathcal P^t-\mathcal K$
associated with the compact part of the Iwasawa decomposition: 
\begin{gather}
\mathscr Q^-(\epsilon)\colon\quad
\tilde t=t,\quad
\tilde x=\frac{\sin\epsilon+x\cos\epsilon}{\cos\epsilon-x\sin\epsilon},\quad
\tilde u=\frac{u}{(\cos\epsilon-x\sin\epsilon)^2}
\end{gather}
and notice that the evaluation of $\mathscr Q^-(\epsilon)$ at $\epsilon=\pi/2$ yields the symmetry
\[
\mathscr Q^-(\pi/2)=
(t,x,u)\mapsto\left(t,-\frac1x,\frac u{x^2}\right).
\]

As noted in~\cite{hydo2000b}, equation~\eqref{eq:HD} is invariant under $\mathscr Q^-(\pi/2)$, which inverts~$x$. 
However, both~\cite{hydo2000b} and the more recent work~\cite{hari2026a} misinterpret this transformation as an independent discrete symmetry,
whereas $\mathscr Q^-(\pi/2)$ in fact belongs to the continuous one-parameter subgroup generated by $\mathcal Q^-$.

\medskip\par\noindent
{\bf Solution generation via $G$.}
The most general form of the transformed counterpart of a given solution $u=h(t,x)$ under the action of~$G$ is
\begin{gather*}
\tilde u=\frac{\nu\Delta}{(\alpha-\gamma x)^2}h\left(\nu^{-3}t-\lambda,\frac{\delta x-\beta}{\alpha-\gamma x}\right)
\end{gather*}
where the notation is adopted from Theorem~\ref{thm:PSG_HD}.

\section{Classification of subalgebras}\label{sec:subalgebras}

When a Lie algebra admits a direct or semidirect sum decomposition into subalgebras (note that at least one summand is necessarily an ideal)
the Lie--Goursat method provides an effective approach to the classification of its subalgebras;
see \cite[Section~2]{wint2004a}, \cite[Section~2]{chap2024b}, and \cite{pate1975a,pate1975b}.
The basic idea is to first classify subalgebras of the individual summands and then construct subalgebras of the entire Lie algebra through appropriate extensions.
This procedure yields a complete list of inequivalent representatives, up to the action of the chosen subgroup of the automorphism group.

We classify the subalgebras of $\mathfrak g$ with respect to two equivalence relations.
The first is induced by the action of the group of inner automorphisms of $\mathfrak g$,
denoted by ${\rm Inn}(\mathfrak g)$.
Notice that ${\rm Inn}(\mathfrak g)\simeq G^\circ$, where $G^\circ$ is the identity component of $G$.
The second equivalence relation is induced by the action of the full point-symmetry group $G$ of~\eqref{eq:HD} on $\mathfrak g$.
In this setting, it is noteworthy that $G\simeq{\rm Aut}(\mathfrak g)$, see Section~\ref{sec:MLIA}.
A similar classification was carried out in~\cite[Section~4]{kova2024a}.

The identity component $G^\circ$ of $G$ is generated by the continuous symmetries 
$\mathscr P^x(\epsilon)$, $\mathscr D^x(\epsilon)$, $\mathscr K(\epsilon)$, $\mathscr P^t(\epsilon)$ and $\mathscr D^t(\epsilon)$.
The entire group $G$ is then generated by $G^\circ$ together with the discrete symmetries $\mathscr I'$ and $\mathscr J'$.
Since the actions of $G^\circ$ and $G$ on the Lie algebra $\mathfrak g$ are entirely determined by their generators,
we list only the non-identity pushforwards below:
\begin{gather*}\arraycolsep=0ex
\begin{array}{lll}
\mathscr P^x(\epsilon)_*\mathcal D^x=\mathcal D+2\epsilon\mathcal P^x,&
\mathscr K(\epsilon)_*\mathcal D^x  =\mathcal D-2\epsilon\mathcal K,&
\mathscr D^x(\epsilon)_*\mathcal P^x=e^{-2\epsilon}\mathcal P^x,
\\[.75ex]
\mathscr P^x(\epsilon)_*\mathcal K  =\mathcal K-\epsilon\mathcal D^x-\epsilon^2\mathcal P^x,\qquad&
\mathscr K(\epsilon)_*\mathcal P^x=\mathcal P^x+\epsilon\mathcal D^x+\epsilon^2\mathcal K,\qquad&
\mathscr D(\epsilon)_*\mathcal K  =e^{2\epsilon}\mathcal K,
\end{array}
\\[0.5ex]
\arraycolsep=0ex
\begin{array}{l}
\mathscr P^t(\epsilon)_*\mathcal D^t=\mathcal D^t-\epsilon\mathcal P^t,\qquad
\mathscr D^t(\epsilon)_*\mathcal P^t=e^{\epsilon}\mathcal P^t,
\end{array}
\\[0.5ex]
\arraycolsep=0ex
\begin{array}{l}
\mathscr I'_*\mathcal P^t=-\mathcal P^t,\qquad
\mathscr J'_*\mathcal P^x=-\mathcal P^x,\qquad
\mathscr J'_*\mathcal K  =-\mathcal K.
\end{array}
\end{gather*}
The action of the one-parameter subgroup $\{\mathscr Q^-(\epsilon)\mid\epsilon\in\mathbb R\}$
on $\mathfrak g$ is given by
\begin{gather*}
\mathscr Q^-(\epsilon)_*\mathcal P^x=\mathcal P^x\cos^2\epsilon-\tfrac12\mathcal D\sin2\epsilon-\mathcal K\sin^2\epsilon,
\\
\mathscr Q^-(\epsilon)_*\mathcal D^x=\mathcal P^x\sin2\epsilon+\mathcal D\cos2\epsilon+\mathcal K\sin2\epsilon,
\\
\mathscr Q^-(\epsilon)_*\mathcal K  =-\mathcal P^x\sin^2\epsilon-\tfrac12\mathcal D\sin2\epsilon+\mathcal K\cos^2\epsilon.
\end{gather*}

\begin{theorem}\label{thm:SubalgebrasUpToInn}
A complete list of $G^\circ$-inequivalent proper subalgebras of the algebra $\mathfrak g$
is exhausted by the following subalgebras:
\begin{gather*}
{\rm 1D}\colon\quad
\mathfrak s_{1.1}^\delta                      =\langle\mathcal P^t+\delta\mathcal D^t\rangle,\quad
\mathfrak s_{1.2}                             =\langle\mathcal D^t\rangle,\quad
\smash{\mathfrak s_{1.3}^{\delta_1,\delta_2}} =\langle\mathcal P^x+\delta_1\mathcal P^t+\delta_2\mathcal D^t\rangle,\quad
\\
\hphantom{{\rm 1D}\colon\quad}
\smash{\mathfrak s_{1.4}^{\nu',\delta}}=\langle\mathcal D^x+\nu'\mathcal P^t+\delta\nu'\mathcal D^t\rangle,\quad
\mathfrak s_{1.5}^{\nu}             =\langle\mathcal D^x+\nu\mathcal D^t\rangle,
\\
\hphantom{{\rm 1D}\colon\quad}
\smash{\mathfrak s_{1.6}^{\mu,\delta}}=\langle\mathcal P^x+\mathcal K+\mu\mathcal P^t+\delta\mu\mathcal D^t\rangle,\quad
\smash{\mathfrak s_{1.7}^{\mu'}}=\langle\mathcal P^x+\mathcal K+\mu'\mathcal D^t\rangle,
\\[1ex]
{\rm 2D}\colon\quad
\mathfrak s_{2.1}               =\langle\mathcal P^t,\mathcal D^t\rangle,\quad
\mathfrak s_{2.2}^{\delta}  =\langle\mathcal P^x,\mathcal P^t+\delta\mathcal D^t\rangle,\quad
\mathfrak s_{2.3}^\varepsilon        =\langle\mathcal P^x+\varepsilon\mathcal D^t,\mathcal P^t\rangle,\quad
\mathfrak s_{2.4}                    =\langle\mathcal P^x,\mathcal D^t\rangle,
\\
\hphantom{{\rm 2D}\colon\quad}
\mathfrak s_{2.5}^{\delta} =\langle\mathcal D^x,\mathcal P^t+\delta\mathcal D^t\rangle,\quad
\mathfrak s_{2.6}          =\langle\mathcal D^x,\mathcal D^t\rangle,\quad
\smash{\mathfrak s_{2.7}^{\nu'}}    =\langle\mathcal D^x+\nu'\mathcal D^t,\mathcal P^t\rangle,
\\
\hphantom{\rm 2D\colon}\quad
\mathfrak s_{2.8}^{\mu'}      =\langle\mathcal P^x+\mathcal K+\mu'\mathcal D^t,\mathcal P^t\rangle,\quad
\mathfrak s_{2.9}^\delta      =\langle\mathcal P^x+\mathcal K,\mathcal P^t+\delta\mathcal D^t\rangle,\quad
\mathfrak s_{2.10}       =\langle\mathcal P^x+\mathcal K,\mathcal D^t\rangle,
\\
\hphantom{\rm 2D\colon}\quad
\smash{\mathfrak s_{2.11}^{\nu',\delta}}=\langle\mathcal P^x,\mathcal D^x+\nu'\mathcal P^t+\delta\nu'\mathcal D^t\rangle,\quad
\mathfrak s_{2.12}^\nu =\langle\mathcal P^x,\mathcal D^x+\nu\mathcal D^t\rangle,\quad
\\[1ex]
{\rm 3D}\colon\quad
\mathfrak s_{3.1}  =\langle\mathcal P^x,\mathcal P^t,\mathcal D^t\rangle,\quad
\mathfrak s_{3.2}  =\langle\mathcal D^x,\mathcal P^t,\mathcal D^t\rangle,\quad
\mathfrak s_{3.3}  =\langle\mathcal P^x+\mathcal K,\mathcal P^t,\mathcal D^t\rangle,
\\
\hphantom{\rm 3D\colon}\quad
\mathfrak s_{3.4}^{\nu}=\langle\mathcal P^x,\mathcal D^x+\nu\mathcal D^t,\mathcal P^t\rangle,\quad
\mathfrak s_{3.5}      =\langle\mathcal P^x,\mathcal D^x,\mathcal D^t\rangle,\quad
\mathfrak s_{3.6}    =\langle\mathcal P^x,\mathcal D^x,\mathcal K\rangle,
\\[1ex]
{\rm 4D}\colon\quad
\mathfrak s_{4.1}    =\langle\mathcal P^x,\mathcal D^x,\mathcal P^t,\mathcal D^t\rangle,\quad
\mathfrak s_{4.2}^\delta=\langle\mathcal P^x,\mathcal D^x,\mathcal K,\mathcal P^t+\delta\mathcal D^t\rangle,\quad
\mathfrak s_{4.3}    =\langle\mathcal P^x,\mathcal D^x,\mathcal K,\mathcal D^t\rangle,
\end{gather*}
where $\delta,\delta_1,\delta_2\in\{-1,0,1\}$, $\varepsilon=\pm1$, $\mu\in\mathbb R$, $\mu'\in\mathbb R\setminus\{0\}$,
$\nu\geqslant0$ and $\nu'>0$.
\end{theorem}

\begin{proof}
Recall that the Lie algebra $\mathfrak g$ is the direct sum of its (mega)ideals $\mathfrak f$ and $\mathfrak r$,
where $\mathfrak f\simeq{\rm sl}(2,\mathbb R)$ and $\mathfrak r\simeq A_{2.1}$.
Similarly, the group $G^\circ$ is the direct product of its normal subgroups, $G^\circ=F^\circ\times R^\circ$,
where $F^\circ$ and $R^\circ$ are the identity
components of the subgroups $F$ and $R$ of $G$, respectively.
Furthermore, the action of $F^\circ$ on $\mathfrak r$ and the action of $R^\circ$ on $\mathfrak f$ are trivial.

It is worth noting that a closely related algebra, ${\rm sl}(2,\mathbb R)\oplus 2A_1$
(where $2A_1$ denotes the two-dimensional abelian Lie algebra),
was studied in \cite[Section~4]{kova2024a}.
There, the authors specialized the Lie--Goursat method to algebras with Levi factor ${\rm sl}(2,\mathbb{R})$
and a two-dimensional radical.
This is why, our classification of the subalgebras of $\mathfrak g \simeq {\rm sl}(2,\mathbb R)\oplus A_{2.1}$
follows the approach in \cite[Lemma~5]{kova2024a}.
For completeness, we present the full proof below, adhering closely to the arguments in \cite[Lemma~5]{kova2024a}.

Since the Lie algebras $\mathfrak f$ and $\mathfrak r$ are realizations of ${\rm sl}(2,\mathbb R)$ and $A_{2.1}$, respectively,
optimal lists of their proper subalgebras are as follows:
\begin{gather*}
\mathfrak f\colon\quad
\langle\mathcal P^x\rangle,\quad
\langle\mathcal D^x\rangle,\quad
\langle\mathcal P^x+\mathcal K\rangle,\quad
\langle\mathcal P^x,\mathcal K\rangle;
\\
\mathfrak r\colon\quad
\langle\mathcal P^t+\delta\mathcal D^t\rangle_{\delta=0,\pm1},\quad
\langle\mathcal D^t\rangle.
\end{gather*}
Denote by $\pi_{\mathfrak f}$ and $\pi_{\mathfrak r}$ the canonical projections
associated with the direct sum decomposition $\mathfrak g=\mathfrak f\oplus\mathfrak r$.
Given a proper subalgebra $\mathfrak s\subset\mathfrak g$,
modulo the $F^\circ$-equivalence, 
we can choose $\pi_{\mathfrak f}\mathfrak s$ to belong to the set of canonical representatives 
$\{\{0\}, \langle\mathcal P^x\rangle,\langle\mathcal D^x\rangle,\langle\mathcal P^x+\mathcal K\rangle,\langle\mathcal P^x,\mathcal K\rangle,\mathfrak f \}$ modulo 
and similarly
$\pi_{\mathfrak r}\mathfrak s\in\{\{0\}, \langle\mathcal P^t+\delta\mathcal D^t\rangle_{\delta=0,\pm1},\langle\mathcal D^t\rangle,\mathfrak r\}$
modulo the $R^\circ$-equivalence.

For any subalgebra $\mathfrak s\subset\mathfrak g$,
the following objects are invariant under the action of $G^\circ$:
\[
\dim\mathfrak s,\quad
[\pi_{\mathfrak f}\mathfrak s]_{F^\circ},\quad
[\mathfrak s\cap\mathfrak r]_{R^\circ}\quad
\mbox{and}\quad
[\pi_{\mathfrak r}\mathfrak s]_{R^\circ},
\]
where $[\pi_{\mathfrak f}\mathfrak s]_{F^\circ}$ denotes the equivalence class of $\pi_{\mathfrak f}\mathfrak s$
modulo the $F^\circ$-equivalence,
and $[\mathfrak s\cap\mathfrak r]_{R^\circ}$ and $[\pi_{\mathfrak r}\mathfrak s]_{R^\circ}$
denote the equivalence classes of $\mathfrak s\cap\mathfrak r$ and $\pi_{\mathfrak r}\mathfrak s$
modulo the $R^\circ$-equivalence.
This means that any two subalgebras with different corresponding tuples
of the invariants introduced above cannot be equivalent.
Consequently, the following numerical values provide important scalar $G^\circ$-invariants:
\[
n:=\dim\mathfrak s,\quad
\hat n:=\dim[\pi_{\mathfrak f}\mathfrak s]_{F^\circ},\quad
\check n:=\dim[\mathfrak s\cap\mathfrak r]_{R^\circ},\quad
m:=\dim[\pi_{\mathfrak r}\mathfrak s]_{R^\circ}.
\]
It is easy to see that $n=\hat n+\check n\leqslant\hat n+m$,
and
$\max(0,m-\hat n)\leqslant\check n\leqslant m\leqslant2$.

We will use the above invariant objects to split the classification of the subalgebras into inequivalent cases.

\medskip\par\noindent	
$\boldsymbol{\hat n=0.}$
This means that $\mathfrak s$ is a subalgebra of the radical $\mathfrak r$ of $\mathfrak g$,
and thus $\mathfrak s$ is equivalent to a subalgebra from the list of inequivalent subalgebras of $\mathfrak r$.
Therefore, we obtain the subalgebras $\mathfrak s_{1.1}^\delta$, $\mathfrak s_{1.2}$, and $\mathfrak s_{2.1}=\mathfrak r$.

\medskip

Before proceeding with classifying subalgebras $\mathfrak s$ with $\hat n=1$,
we recall several simple observations 
that were presented in the proof of \cite[Lemma~5]{kova2024a}.
Since $\hat n=1$, we have $n\leqslant3$.
\begin{itemize}\itemsep=0ex
\item[$(i)$]
If $n=1$, then $\check n=0$, i.e., $\mathfrak s\cap\mathfrak r=\{0\}$.
\item[$(ii)$]
If $n=2$, then $\check n=1$, and hence $\mathfrak s\cap\mathfrak r$ is a proper subalgebra of $\mathfrak s$.
Moreover, if in addition $m=1$, then $\mathfrak s\cap\mathfrak r=\pi_{\mathfrak r}\mathfrak s$,
which in its turn implies $\mathfrak s=\pi_{\mathfrak f}\mathfrak s\oplus\pi_{\mathfrak r}\mathfrak s$.
\item[$(iii)$]
If $n=3$, then $\check n=m=2$.
Hence $\mathfrak s\cap\mathfrak r=\pi_{\mathfrak r}\mathfrak s=\mathfrak r$,
which implies $\mathfrak s=\pi_{\mathfrak f}\mathfrak s\oplus\mathfrak r$.
\end{itemize}

\medskip\par\noindent	
$\boldsymbol{\pi_{\mathfrak f}\mathfrak s=\langle\mathcal P^x\rangle}$.
If $m=0$, then~$\mathfrak s=\mathfrak s_{1.3}^{0,0}$.
Further, we assume $m>0$ and consider the cases with different values of~$n$ separately.

$n=1$.
For $\pi_{\mathfrak r}\mathfrak s=\langle\mathcal P^t+\delta\mathcal D^t\rangle$,
due to $\mathfrak s\cap\mathfrak r=\{0\}$ we obtain
$\mathfrak s=\langle\mathcal P^x+\alpha(\mathcal P^t+\delta\mathcal D^t)\rangle$ for some nonzero constant~$\alpha$.
Acting on $\mathfrak s$ by $\mathscr D^x\big(\tfrac12\ln|\alpha|\big)_*$,
we can always set $\alpha$ to be $\pm1$.
For $\pi_{\mathfrak r}\mathfrak s=\langle\mathcal D^t\rangle$, the arguments are analogous.

$n=2$.
For $\pi_{\mathfrak r}\mathfrak s=\langle\mathcal P^t+\delta\mathcal D^t\rangle$
or $\pi_{\mathfrak r}\mathfrak s=\langle\mathcal D^t\rangle$,
claim $(ii)$ implies
$\mathfrak s=\pi_{\mathfrak f}\mathfrak s\oplus\pi_{\mathfrak r}\mathfrak s$.
For $\pi_{\mathfrak r}\mathfrak s=\langle\mathcal P^t,\mathcal D^t\rangle$,
the cases with $\mathfrak s\cap\mathfrak r=\langle\mathcal P^t+\delta\mathcal D^t\rangle$
and $\mathfrak s\cap\mathfrak r=\langle\mathcal D^t\rangle$
correspond to the subspaces $\langle\mathcal P^x+\nu\mathcal D^t,\mathcal P^t+\delta\mathcal D^t\rangle$
and $\langle\mathcal P^x+\nu\mathcal P^t,\mathcal D^t\rangle$,
where $\nu\ne0$.
Among them, only $\mathfrak s:=\langle\mathcal P^x+\nu\mathcal D^t,\mathcal P^t\rangle$ is a subalgebra.
Acting then on $\mathfrak s$ by $\mathscr D^x\big(\tfrac12\ln|\nu|\big)_*$, we can set $\nu=\pm1$.

$n=3$. We obtain $\mathfrak s=\pi_{\mathfrak f}\mathfrak s\oplus\mathfrak r$ by claim $(iii)$.

In total, this results in the families of subalgebras
$\mathfrak s_{1.3}^{\delta_1,\delta_2}$,
$\mathfrak s_{2.2}^{\delta}$, $\mathfrak s_{2.3}^\varepsilon$, $\mathfrak s_{2.4}$, $\mathfrak s_{3.1}$.

\medskip\par\noindent	
$\boldsymbol{\pi_{\mathfrak f}\mathfrak s=\langle\mathcal D^x\rangle}$.
If $m=0$, then $\mathfrak s=\mathfrak s^0_{1.6}$.
Further, we assume $m>0$ and separately consider cases with different values of~$n$.

$n=1$.
The condition $\pi_{\mathfrak r}\mathfrak s=\langle\mathcal P^t+\delta\mathcal D^t\rangle$
implies that $\check n=0$, and thus $\mathfrak s=\langle\mathcal D^x+\nu\mathcal P^t+\delta\nu\mathcal D^t\rangle$,
where $\nu\ne0$.
Acting on $\mathfrak s$ by $\mathscr Q^-(\pi/2)_*$, we can set $\nu>0$.
The consideration of the condition $\pi_{\mathfrak r}\mathfrak s=\langle\mathcal D^t\rangle$ is the same.
These two cases result in the family of subalgebras~\smash{$\mathfrak s_{1.4}^{\nu'\!,\delta}$} and~\smash{$\mathfrak s_{1.5}^{\nu'}$}
with $\nu'>0$ and $\delta=0,\pm1$.

$n=2$.
If in addition $m=1$, then $\mathfrak s=\pi_{\mathfrak f}\mathfrak s\oplus\pi_{\mathfrak r}\mathfrak s$ due to claim $(ii)$,
and depending on $\pi_{\mathfrak r}\mathfrak s=\mathfrak s\cap\mathfrak r$,
we obtain the subalgebras~\smash{$\mathfrak s_{2.5}^{\delta}=\langle\mathcal D^x,\mathcal P^t+\delta\mathcal D^t\rangle$}
and~\smash{$\mathfrak s_{2.6}=\langle\mathcal D^x,\mathcal D^t\rangle$}.
If $\pi_{\mathfrak r}\mathfrak s=\langle\mathcal P^t,\mathcal D^t\rangle$,
then the cases with
$\mathfrak s\cap\mathfrak r=\langle\mathcal P^t+\delta\mathcal D^t\rangle$ and
$\mathfrak s\cap\mathfrak r=\langle\mathcal D^t\rangle$
correspond to the subspaces $\langle\mathcal D^x+\nu\mathcal D^t,\mathcal P^t+\delta\mathcal D^t\rangle$
and $\langle\mathcal D^x+\nu\mathcal P^t,\mathcal D^t\rangle$ with $\nu>0$ and $\delta=0,\pm1$, respectively.
Among them only $\mathfrak s_{2.7}^{\nu}=\langle\mathcal D^x+\nu\mathcal D^t,\mathcal P^t\rangle$
is a Lie subalgebra.

$n=3$. We straightforwardly obtain $\mathfrak s_{3.2}$.

\medskip\par\noindent	
$\boldsymbol{\pi_{\mathfrak f}\mathfrak s=\langle\mathcal P^x+\mathcal K\rangle}$.
This case is analogous to the previous cases with
$\pi_{\mathfrak f}\mathfrak s=\langle\mathcal P^x\rangle$ and
$\pi_{\mathfrak f}\mathfrak s=\langle\mathcal D^x\rangle$,
except that scaling parameters or gauging their signs are impossible.
We obtain subalgebras~\smash{$\mathfrak s_{1.6}^{\mu,\delta}$}, \smash{$\mathfrak s_{1.7}^{\mu'}$}, \smash{$\mathfrak s_{2.8}^{\mu'}$},
$\mathfrak s_{2.9}^\delta$, $\mathfrak s_{2.10}$ and $\mathfrak s_{3.3}$ with $\mu\in\mathbb R$ and $\delta=0,\pm1$.

\medskip\par\noindent	
$\boldsymbol{\pi_{\mathfrak f}\mathfrak s=\langle\mathcal P^x,\mathcal D^x\rangle}.$
It is then clear that $2\leqslant n\leqslant4$.
If $m=0$, then $\mathfrak s=\mathfrak s^0_{2.12}=\langle\mathcal P^x,\mathcal D^x\rangle$.
Further $m>0$.
We again consider cases with different values of~$n$ separately.

$n=2$.
Then $\check n=0$.
If $\pi_{\mathfrak r}\mathfrak s=\langle\mathcal P^t+\delta\mathcal D^t\rangle$,
then $\mathfrak s=\langle Q^1,Q^2\rangle$,
where
$Q^1=\mathcal P^x+\alpha(\mathcal P^t+\delta\mathcal D^t)$ and
$Q^2=\mathcal D^x+\beta(\mathcal P^t+\delta\mathcal D^t)$.
Since $[Q^1,Q^2]=-2\mathcal P^x\in\langle Q^1,Q^2\rangle$,
we derive $\alpha=0$,
which leads to the family of subalgebras $\mathfrak s_{2.11}^{\nu,\delta}$,
where we can additionally set $\nu>0$.
If $\pi_{\mathfrak r}\mathfrak s=\langle\mathcal D^t\rangle$, then
using analogous arguments, we get the family $\mathfrak s_{2.12}^\nu$ with $\nu>0$.
The case $\pi_{\mathfrak r}\mathfrak s=\langle\mathcal P^t,\mathcal D^t\rangle$
is impossible due to the commutation relations between the involved vector fields.

$n=3$. Hence $\check n=1$.
If $m=1$, then $\mathfrak s\cap\mathfrak r=\pi_{\mathfrak r}\mathfrak s$,
i.e., the algebra~$\mathfrak s$ is the direct sum of its projections on $\mathfrak f$ and $\mathfrak r$,
which results in the subalgebras $\mathfrak s_{3.4}^0$ and $\mathfrak s_{3.5}$
for $\pi_{\mathfrak r}\mathfrak s=\langle\mathcal P^t+\delta\mathcal D^t\rangle$
(here the only admissible value of $\delta$ is $0$)
and $\pi_{\mathfrak r}\mathfrak s=\langle\mathcal D^t\rangle$, respectively.

If $\pi_{\mathfrak r}\mathfrak s=\langle\mathcal P^t,\mathcal D^t\rangle$,
we still have two options for $\mathfrak s\cap\mathfrak r$:
it is either $\langle\mathcal P^t+\delta\mathcal D^t\rangle$ or $\langle\mathcal D^t\rangle$.
The corresponding subspaces are
$\langle\mathcal P^x,\mathcal D^x+\nu\mathcal D^t,\mathcal P^t+\delta\mathcal D^t\rangle$
or $\langle\mathcal P^x,\mathcal D^x+\nu\mathcal P^t,\mathcal D^t\rangle$ with $\nu\ne0$.
Among them, only $\mathfrak s:=\langle\mathcal P^x,\mathcal D^x+\nu\mathcal D^t,\mathcal P^t\rangle$ is a Lie subalgebra.
By this we obtain the subalgebra family $\mathfrak s_{3.4}^{\nu}$, where $\nu>0$.

$n=4$. It is obvious that then $\mathfrak s=\pi_{\mathfrak f}\mathfrak s\oplus\mathfrak r$.
Hence we obtain the subalgebra~$\mathfrak s_{4.1}$.

\medskip\par\noindent	
$\boldsymbol{\pi_{\mathfrak f}\mathfrak s=\langle\mathcal P^x,\mathcal D^x,\mathcal K\rangle}.$
If $n=3$, then the subalgebra~$\mathfrak s$ is a Levi factor of~$\mathfrak g$.
Therefore, by the Levi--Malcev theorem, it is equivalent with respect to an inner automorphism
to the subalgebra $\mathfrak s_{3.6}=\mathfrak f$.

In the case $n=4$ and $m=1$, we clearly have the factorization
$\mathfrak s=\pi_{\mathfrak f}\mathfrak s\oplus\pi_{\mathfrak r}\mathfrak s$
and obtain two families of inequivalent subalgebras, $\mathfrak s_{4.2}^\delta$ and $\mathfrak s_{4.3}$.
The case with $n=4$ and $m=2$ is impossible due to the commutation relations between the involved vector fields.

\medskip\par
For any two subalgebra families listed in the theorem's statement,
the corresponding tuples of $G^\circ$-invariants
$(\dim\mathfrak s,[\pi_{\mathfrak f}\mathfrak s]_{F^\circ}^{},[\pi_{\mathfrak r}\mathfrak s]_{R^\circ},[\mathfrak s\cap\mathfrak r]_{R^\circ})$
are different,
which implies that subalgebras from different families are not $G^\circ$-equivalent.
The absence of conjugated subalgebras within each of the families follows from the above consideration.
\end{proof}

\begin{corollary}\label{cor:GIneqSubalgebras}
A complete list of $G$-inequivalent proper subalgebras of the algebra~$\mathfrak g$
is exhausted by the following subalgebras:
\begin{gather*}
{\rm 1D}\colon\quad
\smash{\mathfrak s_{1.1}^{\delta'}},\quad
\mathfrak s_{1.2},\quad
\smash{\mathfrak s_{1.3}^{\delta_1',\delta_2'}},\quad
\smash{\mathfrak s_{1.4}^{\nu',\delta'}},\quad
\mathfrak s_{1.5}^\nu,\quad
\smash{\mathfrak s_{1.6}^{\nu,\delta'}},\quad
\smash{\mathfrak s_{1.7}^{\nu'}},
\\
{\rm 2D}\colon\quad
\mathfrak s_{2.1},\quad
\smash{\mathfrak s_{2.2}^{\delta'}},\quad
\mathfrak s_{2.3}^1,\quad
\mathfrak s_{2.4},\quad
\smash{\mathfrak s_{2.5}^{\delta'}},\quad
\mathfrak s_{2.6},\quad
\smash{\mathfrak s_{2.7}^{\nu'}},\quad
\mathfrak s_{2.8}^{\nu'},\quad
\smash{\mathfrak s_{2.9}^{\delta'}},\quad
\mathfrak s_{2.10},\quad
\smash{\mathfrak s_{2.11}^{\nu',\delta'}},\quad
\mathfrak s_{2.12}^\nu,
\\
{\rm 3D}\colon\quad
\mathfrak s_{3.1},\quad
\mathfrak s_{3.2},\quad
\mathfrak s_{3.3},\quad
\mathfrak s_{3.4}^\nu,\quad
\mathfrak s_{3.5},\quad
\mathfrak s_{3.6},
\\
{\rm 4D}\colon\quad
\mathfrak s_{4.1},\quad
\smash{\mathfrak s_{4.2}^{\delta'}},\quad
\mathfrak s_{4.3},
\end{gather*}
where $\delta',\delta_1',\delta_2'\in\{0,1\}$, $\nu\geqslant0$, $\nu'>0$.
\end{corollary}

\begin{proof}
The group $G$ is the semidirect product of its identity component $G^\circ$ and the subgroup of discrete symmetries
$G_{\rm d}$ that is generated by the involutions~$\mathscr I'$ and~$\mathscr J'$,
which are presented in Corollary~\ref{cor:DiscreteSyms}.
Obviously, if two subalgebras are $G^\circ$-equivalent, then they are $G$-equivalent.
Observing that the quadruple of $G^\circ$-invariants 
$(\dim\mathfrak s,[\pi_{\mathfrak f}\mathfrak s]_{F^\circ}^{},[\pi_{\mathfrak r}\mathfrak s]_{R^\circ},[\mathfrak s\cap\mathfrak r]_{R^\circ})$
that were used in the proof of Theorem~\ref{thm:SubalgebrasUpToInn},
remains invariant under the action of the full symmetry group $G$.
Consequently, a complete list of $G$-inequivalent proper subalgebras of the algebra~$\mathfrak g$
is contained within the list presented in Theorem~\ref{thm:SubalgebrasUpToInn}.

The only nonidentity actions of the generators~$\mathscr I'$ and~$\mathscr J'$ of $G_{\rm d}$
on the basis elements of $\mathfrak g$ are $\mathscr I'_*\mathcal P^t=-\mathcal P^t$,
$\mathscr J'_*\mathcal P^x=-\mathcal P^x$,
$\mathscr J'_*\mathcal K  =-\mathcal K$.
Hence the action of $G_{\rm d}$ on the list from Theorem~\ref{thm:SubalgebrasUpToInn}
establishes the following equivalences
\begin{gather*}
\mathfrak s_{1.1}^{-1}\simeq\mathfrak s_{1.1}^1,\quad
\mathfrak s_{1.3}^{-1,\delta}\simeq\mathfrak s_{1.3}^{1,\delta},\quad
\mathfrak s_{1.3}^{\delta,-1}\simeq\mathfrak s_{1.3}^{\delta,1},\quad
\mathfrak s_{1.4}^{\nu',-1}\simeq\mathfrak s_{1.4}^{\nu',1},
\\
\mathfrak s_{1.6}^{\mu,-1}\simeq\mathfrak s_{1.6}^{\mu,1},\quad
\mathfrak s_{1.6}^{-\mu,\delta}\simeq\mathfrak s_{1.6}^{\mu,\delta},\quad
\mathfrak s_{1.7}^{-\mu'}\simeq\mathfrak s_{1.7}^{\mu'},
\\
\mathfrak s_{2.1}^{-1}\simeq\mathfrak s_{2.1}^1,\quad
\mathfrak s_{2.3}^{-1}\simeq\mathfrak s_{2.3}^1,\quad
\mathfrak s_{2.5}^{-1}\simeq\mathfrak s_{2.5}^1,\quad
\mathfrak s_{2.8}^{-\mu'}\simeq\mathfrak s_{2.8}^{\mu'},\quad
\mathfrak s_{2.9}^{-1}\simeq\mathfrak s_{2.9}^1,\quad
\mathfrak s_{2.11}^{-\nu',-1}\simeq\mathfrak s_{2.11}^{\nu',1},
\\
\mathfrak s_{4.2}^{-1}\simeq\mathfrak s_{4.2}^1.
\end{gather*}
For each of the above pairs, we exclude the element with the negative value of the parameter
from the list in Theorem~\ref{thm:SubalgebrasUpToInn},
which thus yields a complete list of $G$-inequivalent proper subalgebras of the algebra $\mathfrak g$.
\end{proof}

\begin{remark}
An attempt to classify one-dimensional subalgebras of $\mathfrak g$ was presented in~\cite{hari2026a}
using the method based on the Killing form of the Lie algebra $\mathfrak g$.
The change of basis between their basis $(X_1,X_2,X_3,X_4,X_5)$ and ours
$(\mathcal P^x,\mathcal D^x,\mathcal K,\mathcal P^t,\mathcal D^t)$  is as follows:
\[
X_1\mapsto\mathcal P^t,\quad
X_2\mapsto\mathcal P^x,\quad
X_3\mapsto 3\mathcal D^t-\tfrac12\mathcal D^x,\quad
X_4\mapsto-\tfrac12\mathcal D^x,\quad
X_5\mapsto-\mathcal K.
\]
In \cite[Theorem~2]{hari2026a}, the authors listed an optimal system of one-dimensional subalgebras of~$\mathfrak g$
modulo the action of the inner automorphism group~${\rm Inn}(\mathfrak g)$.
Expressed in our basis, their classification takes the form
\begin{gather}\label{list:IncorrectSubalgebras}
\begin{split}
&\langle\mathcal P^t+c\mathcal P^x-\mu\mathcal K\rangle,\quad
\langle\mathcal P^t-\tfrac d2\mathcal D^x\rangle,\quad
\langle\mathcal P^t+\mu\mathcal P^x-\tfrac d2\mathcal D^x\rangle,\quad
\langle 3\mathcal D^t-\tfrac12\mathcal D^x-\tfrac12b\mathcal D^x\rangle,\quad
\\
&\langle\mathcal P^x-\tfrac d2\mathcal D^x\rangle,\quad
\langle e\mathcal P^x-\mathcal K\rangle,\quad
\langle a\mathcal P^x+3\mathcal D^t-\tfrac12\mathcal D^x-\mu\mathcal K\rangle,\quad
\langle\mu\mathcal P^x+3\mathcal D^t\rangle,
\end{split}
\end{gather}
where $a,b,c,d\in\mathbb R$, $e\in\{-1,0,1\}$ and $\mu\in\{-1,1\}$.
The list~\eqref{list:IncorrectSubalgebras} contains fundamental errors and cannot be considered correct.

Even within the ${\rm sl}(2,\mathbb R)$ subalgebra, the classification is incorrect:
for any $d\in\mathbb R$, the subalgebra $\langle\mathcal P^x-\frac d2\mathcal D^x\rangle$ is conjugate to $\langle\mathcal P^x\rangle$,
and for any $e\in\{-1,0,1\}$ the subalgebra $\langle e\mathcal P^x-\mathcal K\rangle$ is conjugate to $\langle \mathcal P^x+\mathcal K\rangle$.
Moreover, the subalgebra $\langle\mathcal D^x\rangle$ is entirely omitted.
More broadly, almost none of the gauges in~\eqref{list:IncorrectSubalgebras} are properly normalized,
and the entire subalgebra family $\mathfrak s_{1.6}^{\mu,\delta}$ is missing.
Consequently, the list~\eqref{list:IncorrectSubalgebras} from \cite[Theorem~2]{hari2026a} is invalid for performing Lie reductions.
\end{remark}

\section{Lie reductions}\label{sec:Reductions}

We classify Lie reductions of the Harry--Dym equation~\eqref{eq:HD} modulo the action
of the complete point symmetry group $G$,
that is, including the action of the discrete symmetries $\mathscr I'$ and $\mathscr J'$.
For this purpose, one should use the list of one-dimensional $G$-inequivalent subalgebras of $\mathfrak g$
presented in Corollary~\ref{cor:GIneqSubalgebras}.
At the same time, while the basis~\eqref{eq:LieInvAlgebra} is useful for understanding the structure of $\mathfrak g$,
it turns out not to be most suitable for performing Lie reductions.
A similar situation takes place for the list of subalgebras in Corollary~\ref{cor:GIneqSubalgebras}:
from the algebraic perspective, it is a minimal list of  representatives of families of subalgebras
of $\mathfrak g\simeq{\rm sl}(2,\mathbb R)\oplus A_{2.1}$
that are not equivalent under the action of the group $G$ (which is isomorphic to the full automorphism group ${\rm Aut}(\mathfrak g)$).
This is why, in this section, we use the following basis of $\mathfrak g$:
\begin{gather*}
\hat{\mathcal P}^x:=\mathcal P^x,\quad
\hat{\mathcal D}^x:=x\p_x+u\p_x=-\tfrac12\mathcal D^x,\quad
\hat{\mathcal K}  :=x^2\p_x+2xu\p_u=-\mathcal K,
\\
\hat{\mathcal P}^t:=\mathcal P^t,\quad
\hat{\mathcal D}^t:=\mathcal D^t,
\end{gather*}
and additionally rearrange the families of one-dimensional subalgebras from Corollary~\ref{cor:GIneqSubalgebras} as follows:
\begin{gather}\label{eq:SubalgebrasForReductions}
\begin{split}
&\hat{\mathfrak s}_{1.1}^{\delta'}     =\langle\hat{\mathcal P}^t+\delta'\hat{\mathcal D}^t\rangle,\quad
\hat{\mathfrak s}_{1.2}            =\langle\hat{\mathcal D}^t\rangle,
\\
&\hat{\mathfrak s}_{1.3}^{\delta'}=\langle\hat{\mathcal P}^x+\delta'\hat{\mathcal P}^t+\hat{\mathcal D}^t\rangle,\quad
\hat{\mathfrak s}_{1.4}^{\delta'}=\langle\hat{\mathcal P}^x+\delta'\hat{\mathcal P}^t\rangle,\quad
\\
&\smash{\hat{\mathfrak s}_{1.5}^{\nu'}}=\langle\hat{\mathcal D}^x+\nu'\hat{\mathcal P}^t+\nu'\hat{\mathcal D}^t\rangle,\quad
\smash{\hat{\mathfrak s}_{1.6}^{\nu'}}=\langle\hat{\mathcal D}^x+\nu'\hat{\mathcal P}^t\rangle,
\\
&\hat{\mathfrak s}_{1.7}^{\nu'}        =\langle\hat{\mathcal D}^x+\nu'\hat{\mathcal D}^t\rangle,\quad
\hat{\mathfrak s}_{1.8}               =\langle\hat{\mathcal D}^x\rangle,\quad
\\
&\smash{\hat{\mathfrak s}_{1.9}^{\nu,\delta'}}=\langle\hat{\mathcal P}^x+\hat{\mathcal K}+\nu\delta'\hat{\mathcal P}^t+\nu\hat{\mathcal D}^t\rangle,\quad 
\smash{\hat{\mathfrak s}_{1.10}^{\nu'}}=\langle\hat{\mathcal P}^x+\hat{\mathcal K}+\nu'\hat{\mathcal P}^t\rangle.
\end{split}
\end{gather}

In Table~\ref{tab:LieReductionsOfCodim1}, for each of the subalgebras listed in~\eqref{eq:SubalgebrasForReductions},
we present an associated ansatz for $u$ and the corresponding reduced equation.
Throughout this section, $\omega$ and $\varphi(\omega)$ denote the new independent
and dependent variables.
In this section
we mark Lie reductions and all related objects with complex labels $i^*$,
where $i$ and~$*$ is the number of the subalgebra in the list of $1$-dimensional subalgebras of the algebra~$\mathfrak g$,
which is given in~\eqref{eq:SubalgebrasForReductions},
and the list of subalgebra parameters for a subalgebra family, respectively.

\begin{table}[!ht]\footnotesize
\begin{center}
\caption{$G$-inequivalent Lie reductions of codimension one}
\label{tab:LieReductionsOfCodim1}
${ }$\\[-1ex]
\renewcommand{\arraystretch}{1.6}
\begin{tabular}{|l|c|c|l|l|}
\hline
\!no.\!                   & $u$                                & $\omega$  & \hfil Reduced equation \\
\hline
1$^{\delta'}$             &$(\delta't+1)^{-\tfrac13}\varphi$   & $x$       & $\varphi^3\varphi_{\omega\omega\omega}+\tfrac13\delta'\varphi=0$\\
2                         &$t^{-\tfrac13}\varphi$              & $x$       & $\varphi^3\varphi_{\omega\omega\omega}+\tfrac13\varphi=0$ \\
3$^{\delta'}$             &$(t+\delta')^{-\tfrac13}\varphi$          & $x+\ln|t+\delta'|$ & $\varphi^3\varphi_{\omega\omega\omega}+\varphi_\omega+\tfrac13\varphi=0$ \\
4$^{\delta'}$             &$\varphi$   & $t-\delta'x$         
           & $\delta'\varphi^3\varphi_{\omega\omega\omega}+\varphi_\omega=0$ \\
5$^{\nu'}$                &$t^{\frac13}\varphi$  					  & $x-\ln|t|$ & $\nu'\varphi^3\varphi_{\omega\omega\omega}+\epsilon(\omega\varphi_\omega-\varphi)+\tfrac13\epsilon\nu'\varphi=0$ \\
6$^{\nu'}$                &${\rm e}^{\frac t{\nu'}}\varphi$  					 & $x{\rm e}^{-\tfrac t{\nu'}}$ & $\nu'\varphi^3\varphi_{\omega\omega\omega}+\omega\varphi_\omega-\varphi=0$ \\
7$^{\nu'}$                &$|t|^{-\tfrac1{\nu'}+\tfrac13}\varphi$                       & $x|t|^{-\tfrac1{\nu'}}$                    & $\nu'\varphi^3\varphi_{\omega\omega\omega}+\epsilon(\omega\varphi_\omega-\varphi)+\tfrac13\epsilon\nu'\varphi=0$ \\
8                         &$x\varphi$                    & $t$ 	   & $\varphi_\omega=0$\\
9$^{\nu,\delta'}$                 &${\rm e}^{-\tfrac13\nu\arctan x}(x^2+\delta')\varphi$   & $\nu\arctan(x)-\ln|t+\delta'|$  & $\nu^3\varphi^3(\varphi_{\omega\omega\omega}-\varphi_{\omega\omega}+\tfrac13\varphi_\omega)
+4\nu\varphi^3\varphi_\omega$  \\
&&&$\ \ -\tfrac13(\tfrac{\nu^2}9-4)\nu\varphi^4+\epsilon'{\rm e}^\omega\varphi_\omega=0$\\
10$^{\nu'}$                &$(x^2+1)\varphi$           &$\nu'\arctan(x)-t$   				   & $\nu'^3\varphi^3\varphi_{\omega\omega\omega}+4\nu'\varphi^3\varphi_\omega+\varphi_\omega=0$ \\
\hline
\end{tabular}\\[2ex]
Here $\varepsilon':=\sgn t$, $\varphi=\varphi(\omega)$ is the new unknown function of the invariant independent variable~$\omega$,
$\epsilon:=\sgn t$, $\epsilon':=\sgn(t+\delta')$.
\end{center}
\end{table}

The maximal Lie invariance algebras of the reduced equations listed in Table~\ref{tab:LieReductionsOfCodim1}
are as follows:
\begin{gather*}
\mathfrak a_1^0
=\mathfrak a_4^0:=\langle\p_\omega,\ 
\omega\p_\omega,\ 
\omega^2\p_\omega+2\omega\varphi\p_\varphi,\ 
\p_\varphi,\ 
\omega\p_\varphi,\ 
\omega^2\p_\varphi,\ 
\varphi\p_\varphi\rangle,
\\
\mathfrak a_{1}^1=\mathfrak a_2=\langle
\p_\omega,\ 
\omega\p_\omega+\varphi\p_\varphi,\ 
\omega^2\p_\omega+2\omega\varphi\p_\varphi
\rangle,
\\
\smash{\mathfrak a_{3}^{\delta'}}
=\smash{\mathfrak a_{10}^{\nu'}}:=\langle\p_\omega\rangle,
\quad
\mathfrak a_{4}^1:=\langle\p_\omega,\ 
\omega\p_\omega+\tfrac23\varphi\p_\varphi\rangle,
\\
\smash{\mathfrak a_{5}^{\nu'}}
=\smash{\mathfrak a_{6}^{\nu'}}
=\smash{\mathfrak a_{7}^{\nu'}}
=\langle\omega\p_\omega+\varphi\p_\varphi\rangle,
\quad
\mathfrak a_{8}=
\smash{\mathfrak a_{9}^{0,\delta'}}:=\langle\xi(\omega,\varphi)\p_\omega,\eta(\varphi)\p_{\varphi}\rangle,
\\
\smash{\mathfrak a_{9}^{\nu',\delta'}}:=\langle\p_\omega,\ 
\omega\p_\omega+\tfrac13\varphi\p_\varphi\rangle,
\quad
\mathfrak a_{10}:=\langle\p_\omega\rangle.
\end{gather*}

The equation~\eqref{eq:HD} is said to admit {\it hidden symmetries} with respect to a Lie reduction
when the resulting reduced equation possesses Lie symmetries that are not induced by those of the original equation~\eqref{eq:HD}.
To identify which Lie symmetries of the reduced equation~$1.i$ are induced by the symmetries of~\eqref{eq:HD},
we compute the normalizer of the subalgebra~$\hat{\mathfrak s}_{1.i}$ in the algebra~$\mathfrak g$:
\begin{gather*}
{\rm Nor}_{\mathfrak g}(\hat{\mathfrak s}_{1.1}^0)=\mathfrak g,
\quad
{\rm Nor}_{\mathfrak g}(\hat{\mathfrak s}_{1.1}^1)=\langle
\hat{\mathcal P}^x,\hat{\mathcal D}^x,\hat{\mathcal K},\hat{\mathcal P}^t+\hat{\mathcal D}^t
\rangle=\mathfrak f\oplus\hat{\mathfrak s}_{1.1}^1,
\\
{\rm Nor}_{\mathfrak g}(\hat{\mathfrak s}_{1.2})=\langle
\hat{\mathcal P}^x,\hat{\mathcal D}^x,\hat{\mathcal K},\hat{\mathcal D}^t
\rangle=\mathfrak f\oplus\hat{\mathfrak s}_{1.2},
\quad
\smash{{\rm Nor}_{\mathfrak g}(\hat{\mathfrak s}_{1.3}^{\delta'})}=\langle
\hat{\mathcal P}^x,\delta'\hat{\mathcal P}^t+\hat{\mathcal D}^t
\rangle,
\\
{\rm Nor}_{\mathfrak g}(\hat{\mathfrak s}_{1.4}^0)=\langle
\hat{\mathcal P}^x,\hat{\mathcal D}^x,\hat{\mathcal P}^t,\hat{\mathcal D}^t
\rangle
=\hat{\mathfrak s}_{1.4}^0\oplus\mathfrak r,
\quad
{\rm Nor}_{\mathfrak g}(\hat{\mathfrak s}_{1.4}^1)=\langle
\hat{\mathcal P}^x,\hat{\mathcal D}^x+\hat{\mathcal D}^t,\hat{\mathcal P}^t
\rangle,
\\
\smash{{\rm Nor}_{\mathfrak g}(\hat{\mathfrak s}_{1.5}^{\nu'})}
=\langle\hat{\mathcal D}^x,\hat{\mathcal P}^t+\hat{\mathcal D}^t\rangle,
\quad
\smash{{\rm Nor}_{\mathfrak g}(\hat{\mathfrak s}_{1.6}^{\nu'})}=
\langle\hat{\mathcal D}^x,\hat{\mathcal P}^t\rangle,
\quad
\smash{{\rm Nor}_{\mathfrak g}(\hat{\mathfrak s}_{1.7}^{\nu'})}=
\langle\hat{\mathcal D}^x,\hat{\mathcal D}^t\rangle,
\\
{\rm Nor}_{\mathfrak g}(\hat{\mathfrak s}_{1.8})=
\langle\hat{\mathcal D}^x,\hat{\mathcal P}^t,\hat{\mathcal D}^t\rangle
=\hat{\mathfrak s}_{1.8}\oplus\mathfrak r,
\quad
\smash{{\rm Nor}_{\mathfrak g}(\hat{\mathfrak s}_{1.9}^{0,\delta'})}=
\langle\hat{\mathcal P}^x+\hat{\mathcal K},\hat{\mathcal P}^t,\hat{\mathcal D}^t\rangle
=\smash{\hat{\mathfrak s}_{1.9}^{0,\delta'}}\oplus\mathfrak r,
\\
\smash{{\rm Nor}_{\mathfrak g}(\hat{\mathfrak s}_{1.9}^{\nu',\delta'})}=
\langle\hat{\mathcal P}^x+\hat{\mathcal K},\delta'\hat{\mathcal P}^t+\hat{\mathcal D}^t\rangle,
\quad
\smash{{\rm Nor}_{\mathfrak g}(\hat{\mathfrak s}_{1.10}^{\nu'})}=
\langle\hat{\mathcal P}^x+\hat{\mathcal K},\hat{\mathcal P}^t\rangle.
\end{gather*}
The algebra of induced Lie symmetries of reduced equation $i$ is isomorphic to
the quotient algebra ${\rm N}_{\mathfrak g}(\hat{\mathfrak s}_{1.i})/\hat{\mathfrak s}_{1.i}$.
Thus, all Lie symmetries of the reduced equation~$1.i$ are induced by Lie symmetries of the original equation~\eqref{eq:HD}
if and only if $\dim\mathfrak a_i=\dim{\rm N}_{\mathfrak g}(\hat{\mathfrak s}_{1.i})-1$.
Comparing the dimensions of ${\rm N}_{\mathfrak g}(\hat{\mathfrak s}_{1.i})$ and $\mathfrak a_i$, we conclude
that all Lie symmetries of reduced equations~$1^1$,
$2$, $\smash{3^{\delta'}}$, $4^1$, $\smash{5^{\nu'}}$, $\smash{6^{\nu'}}$, $\smash{7^{\nu'}}$, $\smash{10^{\nu'}}$
are induced by Lie symmetries of~\eqref{eq:HD}.
The subalgebras of induced symmetries in the algebras $\mathfrak a_1^0$, $\mathfrak a_4^0$, 
$\mathfrak a_8$, $\smash{\mathfrak a_9^{0,\delta'}}$ and $\smash{\mathfrak a_9^{\nu',\delta'}}$ are:
\begin{gather*}
\tilde{\mathfrak a}_1^0:=\langle\p_\omega,\ 
\omega\p_\omega,\ 
\omega^2\p_\omega+2\omega\varphi\p_\varphi,\ 
\varphi\p_\varphi\rangle,
\quad
\tilde{\mathfrak a}_4^0:=\langle\p_\omega,\ 
\omega\p_\omega,\  
\varphi\p_\varphi\rangle,
\\
\tilde{\mathfrak a}_8=\smash{\tilde{\mathfrak a}_9^{0,\delta'}}:=\langle\p_\omega,\   
\varphi\p_\varphi\rangle,
\quad
\smash{\tilde{\mathfrak a}_9^{\nu',\delta'}}:=\langle\p_\omega\rangle.
\end{gather*}
For each $i\in\{1^0,4^0,8,9^{0,\delta'},9^{\nu',\delta'}\}$, the elements of the complement $\mathfrak a_i \setminus \tilde{\mathfrak a}_i$
are hidden symmetries of equation~\eqref{eq:HD} associated with reduction $i$.
However, for $i\in\{1^0,4^0,8,9^{0,\delta'}\}$, these symmetries are essentially trivial because
their corresponding reduced equations simplify to either $\varphi_{\omega\omega\omega}=0$ or $\varphi_\omega=0$.
Consequently, the only genuinely nontrivial hidden symmetry for equation~\eqref{eq:HD} is $\omega\p_\omega+\tfrac13\varphi\p_\varphi$
and is associated with the reduction $9^{\nu',\delta'}$.

The rest of this section is devoted to integration of the reduced equations listed in Table~\ref{tab:LieReductionsOfCodim1}.

\subsection{Reductions 1 and 2}\label{subsec:Red1And2}

\par\noindent
{\bf 1$^{\delta'}$.}
When $\delta'=0$, the reduced equation is simply $\varphi^3\varphi_{\omega\omega\omega}=0$,
and its general solution is simply
\[
\varphi=c_1\omega^2+c_2\omega+c_3,
\]
where $c_1$, $c_2$ and $c_3$ are arbitrary real constants.
Pulling back this solution with respect to the ansatz,
we obtain the following elementary solution of~\eqref{eq:HD}:
\[
\solution
u=c_1x^2+c_2x+c_3.
\]

For $\delta'=1$, the reduced equation becomes
\begin{equation}\label{eq:Red11}
\varphi^3\varphi_{\omega\omega\omega}+\tfrac13\varphi=0.
\end{equation}
We integrate this equation in detail as follows.

Let $p(\varphi):=\varphi_\omega$ and assume that $\varphi\ne0$.
Then $\varphi_{\omega\omega\omega}=p(p_\varphi)^2+p^2p_{\varphi\varphi}$.
Equation~\eqref{eq:Red11} then takes the form
\[
(p_\varphi)^2+pp_{\varphi\varphi}+\frac{1}{3\varphi^2p}=0.
\]
Since $(p_\varphi)^2+pp_{\varphi\varphi}=\tfrac12(p^2)_{\varphi\varphi}$,
the substitution $p^2=q(\varphi)$ leads to
\begin{gather}
q_{\varphi\varphi}+\frac{2\varepsilon}{3\varphi^2\sqrt q}=0, 
\end{gather}
where $\varepsilon=\pm1$ and $q(\varphi)>0$.

Introducing the logarithmic variable $s:=\ln|\varphi|$,
we have $q_{\varphi\varphi}=\varphi^{-2}(q_{ss}-q_s)$,
which transforms the equation into
\[
q_{ss}-q_s+\frac{2\varepsilon}{3\sqrt q}=0.
\]
Let $k:=6^{\tfrac13}$ and define the variables $\tau$ and $Y(\tau)$ as follows:
\[
\tau:=\frac{k^2}4(q-q_s),\quad
Y(\tau):=\exp(-s/2).
\]
Here $\tau$ is a function of $s$.
The derivatives $\tau_s$ is given by
\begin{gather*}
\tau_s=\frac{k^2}4(q_s-q_{ss})=-\frac{k^2\varepsilon}{6\sqrt q}=-\frac{\varepsilon}{k\sqrt q}
\end{gather*}
since $k^3=6$.
Using $Y_s=-\tfrac12Y$, the derivative $Y_\tau=(\tau_s)^{-1}Y_s$ becomes
\begin{gather*}
Y_\tau=-\frac{k\varepsilon}2\sqrt{q}Y.
\end{gather*}
Differentiating once more with respect to $\tau$ leads to the Airy equation:
\[
Y_{\tau\tau}=\frac{k^2}{4}(q-q_s)Y=\tau Y.
\]
The general solution of this equation is expressed in terms of Airy functions:
\begin{gather*}
Y(\tau):=c_1{\rm Ai}(\tau)+c_2{\rm Bi}(\tau),
\end{gather*}
with the assumption that $(c_1,c_2)\ne(0,0)$.
By definition, $Y(\tau)=\exp(-\tfrac12\ln|\varphi|)$,
which yields
\begin{gather}\label{eq:FormulaForPhi}
\varphi=c_3Y(\tau)^{-2}.
\end{gather}

Since locally $\varphi$ has a constant sign, we have $\varphi_\tau=k\varepsilon\sqrt{q}\varphi$.
Recalling that $p=\varphi_\omega$ and $p=\epsilon\sqrt q$,
we find $\omega_\tau=(\varphi_\omega)^{-1}\varphi_\tau$:
\[
\omega_\tau=k\varphi
\]
which in view of~\eqref{eq:FormulaForPhi} integrates to
\begin{gather}\label{eq:FormulaForOmega}
\omega=c_4+kc_3\int^\tau Y(\zeta)^{-2}{\rm d}\zeta,\quad
k:=6^{\tfrac13}.
\end{gather}

Using the Wronskian of the Airy functions,
${\rm Ai}'(z){\rm Bi}(z)-{\rm Ai}(z){\rm Bi}'(z)=\pi^{-1}$,
we have
\[
\left(\frac{{\rm Ai}(\tau)}{Y(\tau)}\right)_\tau=\frac{c_2}{\pi Y(\tau)^2}.
\]
If $c_2\ne0$, the representation~\eqref{eq:FormulaForOmega} simplifies to:
\[
\omega=c_4+\frac{k\pi c_3{\rm Ai}(\tau)}{c_1c_2{\rm Ai}(\tau)+c_2^2{\rm Bi}(\tau)}
\]
If $c_2=0$, one can readily check 
\[
\left(\frac{{\rm Bi}(\tau)}{{\rm Ai}(\tau)}\right)_\tau=\frac{1}{\pi {\rm Ai}(\tau)^2},
\]
yielding in this case
\[
\omega=c_4+\frac{k\pi c_3{\rm Bi}(\tau)}{c_1{\rm Ai}(\tau)}.
\]

Overall, the general solution of the reduced equation~\eqref{eq:Red11} is given in the following parametric representation:
\begin{gather}\label{eq:RepGenSolRedEq1}
\solutionRedEq
\varphi=\frac{c_3}{(c_1{\rm Ai}(\tau)+c_2{\rm Bi}(\tau))^2},\quad
\omega=c_4+kc_3\int^\tau (c_1{\rm Ai}(\tau)+c_2{\rm Bi}(\tau))^{-2}{\rm d}\zeta,\quad
k:=6^{\tfrac13}.
\end{gather}
Note that $c_3$ can be gauged to $1$ by an appropriate choice of $c_1$ and $c_2$.
Thus, the solution~\eqref{eq:RepGenSolRedEq1} is parameterized by three arbitrary constants,
which is consistent with the fact that equation~\eqref{eq:Red11} is a third-order ordinary differential equation.

Depending on the value of $c_2$, the representation~\eqref{eq:RepGenSolRedEq1} simplifies as follows:
\begin{gather}\label{eq:SolutionRedEq11}
\begin{split}
&\solutionRedEq\ c_2\ne0:\quad 
\varphi=\frac{c_3}{(c_1{\rm Ai}(\tau)+c_2{\rm Bi}(\tau))^2},\quad
\omega=c_4+\frac{k\pi c_3{\rm Ai}(\tau)}{c_1c_2{\rm Ai}(\tau)+c_2^2{\rm Bi}(\tau)},
\\
&\solutionRedEq\ c_2=0:\quad
\varphi=\frac{c_3}{(c_1{\rm Ai}(\tau))^2},\quad
\omega=c_4+\frac{k\pi c_3{\rm Bi}(\tau)}{c_1{\rm Ai}(\tau)}.
\end{split}
\end{gather}
This solution can be pulled back to the solution of the Harry Dym equation~\eqref{eq:HD}:
\begin{gather}\label{eq:SolutionHDRedEq11}
\begin{split}
&\solution
u=\frac{c_3(t+1)^{-\tfrac13}}{(c_1{\rm Ai}(\tau)+c_2{\rm Bi}(\tau))^2},\quad
x=c_4+\frac{k\pi c_3{\rm Ai}(\tau)}{c_1c_2{\rm Ai}(\tau)+c_2^2{\rm Bi}(\tau)},
\quad
c_2\ne0,
\\
&\solution
u=\frac{c_3(t+1)^{-\tfrac13}}{(c_1{\rm Ai}(\tau))^2},\quad
x=c_4+\frac{k\pi c_3{\rm Bi}(\tau)}{c_1{\rm Ai}(\tau)},
\end{split}
\end{gather}
where $k:=6^{\tfrac13}$,
$c_i$, $i=1,\dots,4$, are arbitrary real constants satisfying indicated constraints
and $\tau$ is a real parameter.

\medskip\par\noindent
{\bf 2.}
The reduced equation associated with the subalgebra $\hat{\mathfrak s}_{1.2}$ is exactly~\eqref{eq:Red11},
which was integrated above.
Pulling back the solution~\eqref{eq:SolutionRedEq11}
with respect to the ansatz $u=t^{-\tfrac13}\varphi$ and $\omega=x$ yields:
\begin{gather}\label{eq:SolutionHDRedEq2}
\begin{split}
&\solution
u=\frac{c_3t^{-\tfrac13}}{(c_1{\rm Ai}(\tau)+c_2{\rm Bi}(\tau))^2},\quad
x=c_4+\frac{k\pi c_3{\rm Ai}(\tau)}{c_1c_2{\rm Ai}(\tau)+c_2^2{\rm Bi}(\tau)},
\quad
c_2\ne0,
\\
&\solution
u=\frac{c_3t^{-\tfrac13}}{(c_1{\rm Ai}(\tau))^2},\quad
x=c_4+\frac{k\pi c_3{\rm Bi}(\tau)}{c_1{\rm Ai}(\tau)},\quad
c_1\ne0,
\end{split}
\end{gather}
where $k:=6^{\tfrac13}$,
$c_i$, $i=1,\dots,4$, are arbitrary real constants satisfying indicated constraints
and $\tau$ is a real parameter.

\subsection{Reduction 3}\label{subsec:Red3}

We can reduce the order of the equation $3^{\delta'}$ from Table~\ref{tab:LieReductionsOfCodim1}
\begin{gather}\label{eq:RedEq3}
\varphi^3\varphi_{\omega\omega\omega}+\varphi_\omega+\frac13\varphi=0
\end{gather}
by one similarly as it was done in Section~\ref{subsec:Red1And2}.
Let $p(\varphi):=\varphi_\omega$, the equation~\eqref{eq:RedEq3} then takes the form:
\begin{gather*}
p_\varphi^2+p_{\varphi\varphi}p+\frac1{\varphi^3}+\frac1{3\varphi^2p}=0.
\end{gather*}
In view of $p_\varphi^2+p_{\varphi\varphi}p=\tfrac12(p^2)_{\varphi\varphi}$,
consider the substitution $p^2=:q$, which leads to
\[
q_{\varphi\varphi}+\frac2{\varphi^3}+\frac{2\varepsilon}{3\varphi^2\sqrt q}=0,
\]
where $\varepsilon=\pm1$.
Finally, the substitution $q+\tfrac1\varphi=:r$ leads to the equation
\begin{gather}\label{eq:RedEq3Order}
r_{\varphi\varphi}+\frac{2\varepsilon}{3\varphi^2\sqrt{r-\tfrac1\varphi}}=0.
\end{gather}

This allows us to write the parametric solution of the equation~\eqref{eq:RedEq3}
in terms of the solution of~\eqref{eq:RedEq3Order}:
\begin{gather*}
\solutionRedEq
\omega=\omega_0+\varepsilon\int^\tau\frac{{\rm d}s}{\sqrt{r(s)-\tfrac1s}}\quad\mbox{and}\quad
\varphi(\tau)=\tau,
\end{gather*}
where $\omega_0$ is an arbitrary real constant, $r$ is a solution of~\eqref{eq:RedEq3Order}, $\varepsilon=\pm1$ and
$\tau$ is a real parameter.
Pulling back this solution with respect to the ansatz constructed with the subalgebra $\hat{\mathfrak s}_{1.3}^{\delta'}$,
we obtain the following solution of the Harry Dym equation:
\begin{gather*}
\solution
x=x_0-\ln|t+\delta'|+\varepsilon\int^\tau\frac{{\rm d}s}{\sqrt{r(s)-\tfrac1s}}\quad\mbox{and}\quad
u(\tau)=(t+\delta')^{-\tfrac13}\tau,
\end{gather*}
where $x_0$ is an arbitrary real constant, $r(s)$ is a solution of~\eqref{eq:RedEq3Order}, $\varepsilon=\pm1$ and
$\tau$ is a real parameter.

\subsection{Reduction~4}

When $\delta'=0$, the reduced equation is $\varphi_\omega=0$ trivially integrates to $\varphi=c_1\omega+c_2$.
Pulling this solution back with respect to the ansatz gives us the following solution of the equation~\eqref{eq:HD}:
\[
\solution
u=c_1t+c_2
\]

When $\delta'=1$, the reduced equation takes the form
\begin{gather}\label{eq:RedEq4}
\varphi^3\varphi_{\omega\omega\omega}+\varphi_\omega=0.
\end{gather}
It can be integrated using the same technique as in previous sections.
Let $p(\varphi):=\varphi_\omega$ and assume that $\varphi\ne0$.
The reduced equation~\eqref{eq:RedEq4} takes the following form:
\begin{gather*}
(p^2)_{\varphi\varphi}+\frac{2}{\varphi^3}=0.
\end{gather*}
This equation obviously integrates to
\[
p^2=-\frac{1}{\varphi}+c_1\varphi+c_2.
\]
This leads to the following parametric representation of the solution of~\eqref{eq:RedEq4}
\begin{gather*}
\solutionRedEq
\omega:=c_3+\varepsilon\int^\zeta\frac{\sqrt\xi{\rm d}\xi}{\sqrt{c_1\xi^2+c_2\xi-1}},\quad
\varphi:=\zeta.
\end{gather*}
The recovered representation involves an elliptic integral of the second kind:
$\int\xi y^{-1}{\rm d}\xi$, where $y^2=\xi(c_1\xi^2+c_2\xi-1)$
is an elliptic curve.
Pulling this solution back with respect to the ansatz yields the following
parametric solution of the Harry Dym equation:
\[
\solution
x:=t+c_3+\varepsilon\int^\zeta\frac{\sqrt\xi{\rm d}\xi}{\sqrt{c_1\xi^2+c_2\xi-1}},\quad
u:=\zeta,
\]
where $c_1$ and $c_2$ are arbitrary real constants.

\subsection{Reductions 5 and 7}

Both Lie reductions with respect to the subalgebras $\hat{\mathfrak s}_{1.5}^{\nu'}$ and $\hat{\mathfrak s}_{1.7}^{\nu'}$
result in the equation
\begin{gather}\label{eq:RedEq5}
\nu'\varphi^3\varphi_{\omega\omega\omega}+\epsilon(\omega\varphi_\omega-\varphi)+\tfrac13\epsilon\nu'\varphi=0,
\end{gather}
where we recall that $\nu'$ is an arbitrary positive real constant
and $\epsilon:=\sgn t$.
We can reduce the order of~\eqref{eq:RedEq5}.

The equation~\eqref{eq:RedEq5} is invariant under the vector field $\omega\p_\omega+\varphi\p_\varphi$.
Consider the corresponding invariant variable $s:=\ln|\omega|$ and the ansatz $\varphi:=\omega q(s)$,
where $q$ is a smooth function of the parameter $s$.
We then have $\varphi_\omega=q+q_s$ and $\varphi_{\omega\omega\omega}=(q_{sss}-q_s)\omega^{-2}$.
Substituting these expressions into~\eqref{eq:RedEq5} yields the third-order autonomous system:
\begin{gather}\label{eq:RedEqSubstituted1}
\nu'q^3(q_{sss}-q_s)+\epsilon q_s-\tfrac13\nu'q=0.
\end{gather}
Consider now $p(q):=(q_s)^{-1}$.
We have that 
\[
q_{sss}=-\frac{p_{qq}}{p^4}+\frac{3p_q{}^2}{p^5}.
\]
Substituting the expression for $q_{sss}$ into~\eqref{eq:RedEqSubstituted1} leads to
\begin{gather*}
p_{qq}-\frac{3p_q{}^2}p+\left(1-\frac{\epsilon}{\nu'q^3}\right)p^3+\frac{p^4}{3q^2}=0.
\end{gather*}
Since $p_{qq}-3p_q{}^2p^{-1}=-p^3(p^{-2})_{qq}/2$,
we use another substitution is $w(q):=p(q)^{-2}$,
which leads to the equation
\[
w_{qq}-2+\frac{2\epsilon}{\nu'q^3}-\frac{2}{3q^2\sqrt w}=0.
\]
Finally, the substitution $w:=v(q)+q^2-\epsilon/(\nu'q)$
leads to the following equation:
\begin{gather}\label{eq:FinalRedEq5}
v_{qq}-\frac{2}{3q^2\sqrt{v+q^2-\frac\epsilon{\nu'q}}}=0.
\end{gather}
This results in the following parametric solution of the reduced equation~\eqref{eq:RedEq5}:
\begin{gather*}
\solutionRedEq
\omega=\omega_0\exp\left(\int^q\frac{\varepsilon{\rm d}r}{\sqrt{v(r)+r^2-\frac\epsilon{\nu'r}}}\right),\quad
\varphi=\omega(q)q,
\end{gather*}
where $v$ is an arbitrary solution of~\eqref{eq:FinalRedEq5}, $\omega_0$ is an arbitrary real constant, $\nu'>0$
and $q$ is a real parameter.
Pulling this solution back with respect to the ansatz given in Table~\ref{tab:LieReductionsOfCodim1} (cases~5 and~7),
we derive the solutions of the following invariant Harry Dym equation:
\begin{gather*}
\solution
x=\omega_0\exp\left(\int^q\frac{\varepsilon{\rm d}r}{\sqrt{v(r)+r^2-\frac\epsilon{\nu'r}}}\right)+\ln|t|,\quad
u=t^{\frac13}q\big(x(q)-\ln|t|\big),
\\
\solution
x=|t|^{\frac1{\nu'}}\omega_0\exp\left(\int^q\frac{\varepsilon{\rm d}r}{\sqrt{v(r)+r^2-\frac\epsilon{\nu'r}}}\right),\quad
u=|t|^{-\frac1{\nu'}}x(q)q.
\end{gather*}

\subsection{Reduction 6}

We can reduce the order of the reduced equation
\begin{gather}\label{eq:Reduction6}
\nu'\varphi^3\varphi_{\omega\omega\omega}+\omega\varphi_\omega-\varphi=0
\end{gather}
using the similar technique as in the previous section.
Consider the invariant variable $s:=\ln|\omega|$ and the ansatz $\varphi:=\omega q(s)$,
where $q$ is a smooth function of the parameter $s$.
This leads to an autonomous third-order equation
\begin{gather*}
\nu'q^3(q_{sss}-q_s)+q_s=0.
\end{gather*}
Now let $p(q)=q_s$.
We arrive at the second-order equation
\begin{gather}\label{eq:MappedRedEq6}
\nu'q^3p\big((p_q)^2+pp_{qq}-1\big)+p=0.
\end{gather}
If $p=0$, we straightforwardly obtain the solution
\[
\solutionRedEq
\varphi:=c\omega
\]
of~\eqref{eq:Reduction6},
where $c$ is an arbitrary real constant.
Pulling this solution back with respect to the corresponding ansatz
gives an elementary solution
\[
\solution
u=cx.
\]
This solution also arises from the reduced equation 8 from Table~\ref{tab:LieReductionsOfCodim1}.

If $p\ne0$, we divide~\eqref{eq:MappedRedEq6} by $p$
and obtain
\[
(p_q)^2+pp_{qq}=1-\frac1{\nu'q^3}.
\]
Observing that $(p_q)^2+pp_{qq}=\tfrac12(p^2)_{qq}$,
integration gives
\[
p^2=q^2-\frac1{\nu'q}+2c_1q+c_2.
\]
Consequently
\[
q_s=\pm\sqrt{q^2-\frac1{\nu'q}+2c_1q+c_2},
\]
leading to the quadrature
\[
s=c_3\pm\int^q\frac{{\rm d}r}{\sqrt{r^2-\frac1{\nu'r}+2c_1r+c_2}}.
\]
Therefore, we obtain the following parametric solution of the reduced equation~\eqref{eq:Reduction6}:
\begin{gather*}
\solutionRedEq
\omega=c_3\exp\left(\pm\int^q\frac{{\rm d}r}{\sqrt{r^2-\frac1{\nu'r}+2c_1r+c_2}}\right),\quad
\varphi=q\omega(q),
\end{gather*}
where $c_1$, $c_2$ and $c_3$ are arbitrary constants
and $q$ is a real parameter.
The integral in the representation of $\omega$ is an elliptic integral.
The pullback of the derived solution with respect to the ansatz given in case 6 of Table~\ref{tab:LieReductionsOfCodim1} is
\[
\solution
x=c_3\exp\left(\frac t{\nu'}\pm\int^q\frac{{\rm d}r}{\sqrt{r^2-\frac1{\nu'r}+2c_1r+c_2}}\right),\quad
u=qx(q).
\]

\subsection{Reduction 9}

For the reduced equation
\begin{gather}\label{eq:Reduction9}
\nu^3\varphi^3(\varphi_{\omega\omega\omega}-\varphi_{\omega\omega}+\tfrac13\varphi_\omega)
+4\nu\varphi^3\varphi_\omega-\tfrac13(\tfrac{\nu^2}9-4)\nu\varphi^4+\epsilon'{\rm e}^\omega\varphi_\omega=0,
\end{gather}
we evidently have $\varphi=c$ if $\nu=0$,
which gives the solution
\[
\solutionRedEq
u=c{\rm e}^{-\tfrac13\nu\arctan x}(x^2+\delta')
\]
of the Harry Dym equation~\eqref{eq:HD}.

Hence, we now assume that $\nu=\nu'>0$.
Consider the parameter-function
\begin{gather}\label{eq:Red9Q}
q=\varphi(\omega){\rm e}^{-\omega/3}
\end{gather}
and define an auxiliary function $p=p(q)$:
\[
p(q):=\frac13(q_\omega)^{-1}=\frac{{\rm e}^{\omega/3}}{3\varphi_\omega-\varphi}.
\]
Substituting these expressions into~\eqref{eq:Reduction9} yields the following second-order equation for $p(q)$:
\begin{equation}\label{eq:Red9ODEforP}
p_{qq}-\frac{3(p_q)^2}p-\frac{9(8\nu'q^3+\epsilon')}{\nu'^3q^2}\,p^4
-\frac{9(4\nu q^3+\epsilon')}{\nu^3q^3}\,p^3
=0.
\end{equation}
We can also set $p=v(q)^{-1/2}$, which then yields
\[
p_{qq}-\frac{3(p_q)^2}{p}
=-\frac12v^{-3/2}v_{qq}.
\]
This allows us to rewrite~\eqref{eq:Red9ODEforP} as follows:
\begin{equation}\label{eq:Red9EqOnV}
v_{qq}
+\frac{18(8\nu'q^3+\epsilon')}{\nu'^3q^2\sqrt{v}}
+\frac{18(4\nu'q^3+\epsilon')}{\nu'^3q^3}
=0.
\end{equation}
Therefore, we can write a parametric solution of the reduced equation~\eqref{eq:Reduction9}
as follows:
\begin{gather*}
\solutionRedEq
\omega=3\int^q v(s)^{-1/2}{\rm d}s,\quad
\varphi=q\exp\!\left(\frac{\omega(q)}{3}\right),
\end{gather*}
where $v$ is an arbitrary solution of~\eqref{eq:Red9EqOnV}. 
Pulling this solution back with respect to the ansatz given in case 9 of Table~\ref{tab:LieReductionsOfCodim1}
gives the following solution of the Harry Dym equation:
\begin{gather*}
\solution
x=\tan\left(\frac3{\nu'}\int^q v(s)^{-1/2}{\rm d}s+\frac1{\nu'}\ln|t+\delta'|\right),\quad
u=q\big(x(q)^2+\delta'\big)(t+\delta').
\end{gather*} 

\subsection{Reduction~10}

The last reduced equation is
\begin{gather}\label{eq:Red10}
\nu'^3\varphi^3\varphi_{\omega\omega\omega}+4\nu'\varphi^3\varphi_\omega+\varphi_\omega=0.
\end{gather}
We are searching for non-constant solutions of~\eqref{eq:Red10}.
Let $p(\varphi):=\varphi_\omega$.
Expressing derivatives of $\varphi$ in terms of $p$ and substituting them into~\eqref{eq:Red10}
and subsequently dividing by $p$ yields the equation
\[
\nu'^3\varphi^3\big(
(p_\varphi)^2+pp_{\varphi\varphi}
\big)+4\nu'\varphi^3+1=0
\]
or, equivalently,
\[
\frac12(p^2)_{\varphi\varphi}=-\frac{4}{\nu'^2}-\frac1{\nu'^3\varphi^3}.
\]
Integrating the last equation twice results in
\begin{equation*}
p^2
=-\frac{4\varphi^2}{\nu'^2}
-\frac{1}{\nu'^3\varphi}
+2c_1\varphi+c_2.
\end{equation*}
Since $p=\varphi_\omega$, we derive the parametric representation of a solution of~\eqref{eq:Red10}:
\begin{gather*}
\solutionRedEq
\omega=c_3\pm\int^q\frac{{\rm d}s}{
\sqrt{
2c_1s+c_2-\tfrac{4s^2}{\nu'^2}
-\tfrac{1}{\nu'^3s}
}},\quad
\varphi=q,
\end{gather*}
where $c_1$, $c_2$ and $c_3$ are arbitrary real constants
and $q$ is a real parameter.
For generic values of the parameters, the integral in the parametric representation for $\omega$ is an elliptic integral. 

The pullback of the obtained solution with respect to the ansatz given in case 10 of Table~\ref{tab:LieReductionsOfCodim1}
leads to the following solution of~\eqref{eq:HD}:
\begin{gather*}
\solution
x=\tan\left(\frac{c_3}{\nu'}\pm\frac1{\nu'}\int^q\frac{{\rm d}s}{
\sqrt{
2c_1s+c_2-\tfrac{4s^2}{\nu'^2}
-\tfrac{1}{\nu'^3s}
}}+\frac t{\nu'}\right),\quad
\varphi=(x^2+1)q.
\end{gather*}

\section{Conservation laws}\label{sec:ConsLaws}

\subsection{Preliminaries}\label{sec:ConsLawsPrelim}

To make the presentation of the results of this section
self-contained, and also to fix the notation,
we recall the basic facts regarding conservation laws for a (1+1)-dimensional evolution equation of the form
\begin{equation}\label{eq:EvolEq}
\mathcal E\colon\quad
u_t=F(x,u,u_x,\dots,u_m),
\end{equation}
where $F$ is a smooth function of its arguments
such that $F_t=0$ and $F_{u_m}\ne0$.
We rely primarily on the approach outlined in \cite[Section 3]{popo2010a},
as well as in the classic textbooks \cite{blum2002A,blum2010A,olve1993A}.

For any evolution equation of the form~\eqref{eq:EvolEq},
it can be assumed that the relevant conserved quantities, such as densities and characteristics,
do not depend on time derivatives of the function~$u$ or on mixed derivatives.
We denote the jet $\partial^k u/\partial x^k$ by $u_k$.

Following~\cite{olve1993A}, a smooth function of $t$, $x$
and a finite number of derivatives $u_k$ is called a \textit{differential function}.
Given a differential function $f$,
its order (denoted by $\ord f$) is the greatest integer $k$ such that $f_{u_k}\ne0$
such that $f_{u_j}=0$ for all $j>k$.
For $f=f(t,x)$, we assume convention that $\ord f=0$.

Thus for an equation~\eqref{eq:EvolEq},
we consider {\it conserved vectors}  of the form $(\rho,\sigma)$,
where $\rho$ and $\sigma$ are differential functions which satisfy the condition
\begin{equation}\label{eq:ConservedCurrent}
{\rm D}_t\rho+{\rm D}_x\sigma=0\mod\check{\mathcal E},
\end{equation}
where $\check{\mathcal E}$ means the equation $\mathcal E$ together with all its differential consequences
and notation $\mod\check{\mathcal E}$ means that the condition${\rm D}_t\rho+{\rm D}_x\sigma=0$
is considered on solutions of the system $\check{\mathcal E}$.
The operators~${\rm D}_t$ and ${\rm D}_x$ denote the total derivatives with respect to $t$ and $x$.
Here $\rho$ is the {\it density} and $\sigma$ is the {\it flux} of the conserved vector $(\rho,\sigma)$.
Let
\[
{\rm E}_u:=\sum_{i=0}^\infty(-{\rm D}_x)^i\p_{u_i},\quad
f_*:=\sum_{i=0}^\infty f_{u_i}{\rm D}_x^i,\quad
f_*^\dag=\sum_{i=0}^\infty (-{\rm D}_x)^i\circ f_{u_i}
\]
denote the Euler operator,
Fr\'echet derivative of a differential function $f$
and its formal adjoint, respectively.

A conserved vector is called {\it trivial} if it satisfies the condition ${\rm D}_t\rho+{\rm D}_x\sigma=0$
is satisfied on the entire jet space.
Two conserved vectors are called {\it equivalent}
if their difference is a trivial conserved vector.
A {\it conservation law} of $\mathcal E$ is an equivalence class of conserved vectors of $\mathcal E$.
The set ${\rm CL}(\mathcal E)$ of conservation laws of $\mathcal E$ is a real vector space
in which the zero element is the set of trivial conservation laws.
We denote an element of the space ${\rm CL}(\mathcal E)$ by $[\rho,\sigma]$;
the notation in brackets represents the equivalence class of the conserved vector $(\rho,\sigma)$.

According to Hadamard's lemma~\cite[Proposition~2.11]{olve1993A},
for any conservation law $[\rho,\sigma]$, there exists a unique differential function $\Lambda$
called {\it characteristic} \footnote{
It is also referred to as a {\it multiplier} in \cite{anco1997a,blum2002A,blum2010A}.
}
such that for any representative $(\hat\rho,\hat\sigma)$ of the equivalence class $[\rho,\sigma]$
we have that the condition
\begin{gather}\label{eq:CharacteristicOfEvolEq}
{\rm D}_t\hat\rho+{\rm D}_x\hat\rho=\Lambda(u_t-F).
\end{gather}
It is important to emphasize that, unlike condition~\eqref{eq:ConservedCurrent},
condition~\eqref{eq:CharacteristicOfEvolEq} holds over the entire jet space.

The left-hand side of~\eqref{eq:CharacteristicOfEvolEq} is a total divergence,
and it is known, see, for example, \cite[Theorem~4.7]{olve1993A}, that the space of total divergences
constitutes the kernel of the Euler operator~${\rm E}_u$.
Therefore, by applying~${\rm E}_u$ to both sides of~\eqref{eq:CharacteristicOfEvolEq},
we obtain the determining equation for the characteristic $\Lambda$:
\begin{gather*}
{\rm E}_u\big(\Lambda(u_t-F)\big)=0.
\end{gather*}
Thus, the characteristic $\Lambda$ of any conservation law satisfies the equation
\begin{gather}\label{eq:DeterminingEqForCosymmetry}
\Lambda_t+\Lambda_*F+F_*^\dag\Lambda=0.
\end{gather}
However, in general, a solution of~\eqref{eq:DeterminingEqForCosymmetry}
is not necessarily a characteristic of a conservation law.
Solutions of~\eqref{eq:DeterminingEqForCosymmetry} are called {\it cosymmetries}.

It is well known, see, e.g., \cite{popo2010a}, that the characteristic of the conservation law associated with a conserved vector $(\rho,\sigma)$
equals ${\rm E}_u(\rho)$.
Therefore, a necessary and sufficient condition for a cosymmetry $\Lambda$
of an evolution equation~\eqref{eq:EvolEq} to be a characteristic of a conservation law
is
\[
\Lambda_*=\Lambda_*^\dag.
\]
This condition means that the Fr\'echet derivative of $\Lambda$ is self-adjoint.
In particular, this implies that the order of $\Lambda$ is even.

We denote the space of characteristics of the equation $\mathcal E$ by $\mathscr C(\mathcal E)$ or,
when $\mathcal E$ is clear from the context, by $\mathscr C$.
The space of characteristics $\mathscr C$ possesses a natural filtration defined by the order of its elements:
\[
\mathscr C=\bigcup_{k\in\mathbb N}\mathscr C_k,\quad
\mathscr C_k:=\{\Lambda\in\mathscr C\mid\ord\Lambda\leqslant k\}.
\]
We denote the quotient space $\mathscr C_k/\mathscr C_{k-1}$ by $\mathscr C_{[k]}$.
Note that when $k$ is an odd number (i.e., $k=2m-1$ for some $m\in\mathbb N$),
then $\dim(\mathscr C_{2m-1}/\mathscr C_{2m-2})=0$.

\subsection{Application to Harry Dym equation}

It is well known that the Harry Dym equation~\eqref{eq:HD} is an integrable nonlinear evolution equation
possessing a bi-Hamiltonian structure and an infinite hierarchy of commuting flows and conservation laws,
see, e.g.,~\cite{fels2019a}.
The equation admits two compatible Hamiltonian operators
\[
\mathfrak D_0=u^3{\rm D}_x^3u^3,\qquad
\mathfrak D_1=u^2{\rm D}_xu^2,
\]
where ${\rm D}_x$ denotes the total derivative with respect to $x$.
The two Hamiltonian representations of~\eqref{eq:HD} are
\[
u_t=\mathfrak D_0\frac{\delta\mathcal H_0}{\delta u}
=\mathfrak D_1\frac{\delta\mathcal H_1}{\delta u},
\]
where
\[
\mathcal H_0=-\int\frac{1}{u}{\rm d}x,
\qquad
\mathcal H_1=-\frac12\int\frac{u_x^2}{u}{\rm d}x.
\]
Here we denote functionals in the spirit of~\cite[Section~7.1]{olve1993A}
as equivalence classes of differential functions up to adding total divergences.
The recursion operator for the Harry Dym equation is
\[
\mathcal R:=\mathfrak D_1^{-1}\mathfrak D_0.
\]
Since $\mathfrak D_1^{-1}$ is understood as a formal inverse,
its action is considered on those differential functions for which the resulting expression is well-defined and local.

The recursion operator $\mathcal R$ acts on cosymmetries of the Harry Dym equation.
In particular, whenever $\mathcal R(\Lambda)$ is well defined and local,
it is again a cosymmetry provided that $\Lambda$ is a cosymmetry, \cite{olve1977a}.
Thus, starting from a suitable seed cosymmetry, one can generate a hierarchy of cosymmetries and
the corresponding hierarchy of conservation laws.

The space of conservation laws of the Harry Dym equation with density order not greater than one
was described in~\cite{popo2010a}.
Passing from the conservation-law densities to the cosymmetries,
we obtain the following five linearly independent characteristics:
\begin{gather}\label{eq:LowOrderChar}
\begin{split}
&\Lambda^1:=\frac1{u^2},\quad
\Lambda^2:=\frac1{u^3},\quad
\Lambda^3:=\frac x{u^3},\quad
\Lambda^4:=\frac{x^2}{2u^3}
\\
&\mbox{and}\quad
\Lambda^5:=\mathcal R(\Lambda^1)=\frac{2uu_{xx}-u_x^2}{2u^2}.
\end{split}
\end{gather}

Note that
\[
\mathfrak D_0(\Lambda^2)
=\mathfrak D_0(\Lambda^3)
=\mathfrak D_0(\Lambda^4)=0.
\]
Consequently, we have
\[
\langle\Lambda^2,\Lambda^3,\Lambda^4\rangle
\subseteq\ker\mathcal R.
\]

Using the package {\sf Jets}~\cite{BaranMarvan,marv2009a} for the computer algebra system {\sf Maple},
we computed the characteristics of~\eqref{eq:HD} of differential order not greater than eight.
The result is as follows: 
the space of characteristics of the Harry Dym equation~\eqref{eq:HD} of differential order not greater than eight
is spanned by
\begin{gather*}
\Lambda^1,\quad
\Lambda^2,\quad
\Lambda^3,\quad
\Lambda^4,\quad
\Lambda^5=\mathcal R(\Lambda^1),
\\
\Lambda^6:=\mathcal R^2(\Lambda^1),\quad
\Lambda^7:=\mathcal R^3(\Lambda^1),\quad
\Lambda^8:=\mathcal R^4(\Lambda^1).
\end{gather*}

Note that the orders of the characteristics $\Lambda^1, \dots, \Lambda^4$ are equal to zero;
$\mathscr C_0=\langle\Lambda^1,\Lambda^2,\Lambda^3,\Lambda^4\rangle$,
and we have the following:
\begin{gather*}
\mathscr C_2=\langle \mathcal R(\Lambda^1)\rangle\oplus\mathscr C_0,\\
\mathscr C_4=\langle \mathcal R^2(\Lambda^1)\rangle\oplus\mathscr C_2,\\
\mathscr C_6=\langle \mathcal R^3(\Lambda^1)\rangle\oplus\mathscr C_4,\\
\mathscr C_8=\langle \mathcal R^4(\Lambda^1)\rangle\oplus\mathscr C_6.
\end{gather*}
This computational observation led us to the proof of the following proposition.

\begin{proposition}\label{prop:DimOfCharacteristics}
For any $n\in\mathbb N$ we have that $\mathscr C_{[2n]}=\mathscr C_{2n}/\mathscr C_{2n-2}$ 
and the dimension of the quotient space $\mathscr C_{[2n]}$ 
is less or equal than one, $\dim\mathscr C_{[2n]}\leqslant 1$.
\end{proposition}

\begin{proof}
By the discussion in Section~\ref{sec:ConsLawsPrelim},
any characteristic $\Lambda=\Lambda(t,x,u,u_1,\dots,u_m)$ must be of even order,
$m=2n$ for some $n$.
Hence, for any $n\in\mathbb N$, we have the equality of the components of the filtration of $\mathscr C$:
$\mathscr C_{2n-1}=\mathscr C_{2n-2}$.
Hence, $\mathscr C_{[2n]}:=\mathscr C_{2n}/\mathscr C_{2n-1}=\mathscr C_{2n}/\mathscr C_{2n-2}$
and $\mathscr C_{[2n-1]}=\{0\}$.

Now consider an even-order differential function $\Lambda=\Lambda(t,x,u,u_1,\dots,u_m)$,
$m=2n$.
$\Lambda$ is a characteristic of the Harry Dym equation~\eqref{eq:HD}
if and only if
\begin{gather*}\label{eq:CharacteristicHD}
{\rm E}_u\big(\Lambda(u_t-u^3u_{xxx})\big)=0,
\end{gather*}
which expands to
\begin{gather}\label{eq:DetEqForCharacteristics}
-{\rm D}_t\Lambda+6u_1^3\Lambda+18uu_1u_2\Lambda+18uu_1^2{\rm D}_x\Lambda+9u^2u_2{\rm D}_x\Lambda
+9u^2u_1{\rm D}_x^2\Lambda+u^3{\rm D}_x^3\Lambda=0.
\end{gather}
We expand the expressions for the total derivative operators acting on $\Lambda$ appearing in~\eqref{eq:DetEqForCharacteristics}:
\begin{gather*}
{\rm D}_t\Lambda=\Lambda_t+\sum_{i=0}^mu_{i,t}\Lambda_{u_i}
=\Lambda_t+\sum_{i=0}^m{\rm D}_x^i(u^3u_3)\Lambda_{u_i},
\\
{\rm D}_x\Lambda=\Lambda_x+\sum_{i=0}^mu_{i+1}\Lambda_{u_i},
\\
{\rm D}_x^2\Lambda=\Lambda_{xx}+2\sum_{i=0}^mu_{i+1}\Lambda_{xu_i}+\sum_{i=0}^mu_{i+2}\Lambda_{u_i}+\sum_{i,j=0}^mu_{i+1}u_{j+1}\Lambda_{u_iu_j}
\\
{\rm D}_x^3\Lambda=\Lambda_{xxx}+\sum_{i=0}^mu_{i+1}\Lambda_{xxu_i}+2\sum_{i=0}^mu_{i+2}\Lambda_{xu_i}+2\sum_{i,j=0}^mu_{i+1}u_{j+1}\Lambda_{xu_iu_j}
\\
\hphantom{{\rm D}_x^3\Lambda=}\quad+\sum_{i=0}^mu_{i+3}\Lambda_{u_i}+3\sum_{i,j=0}^mu_{i+2}u_{j+1}\Lambda_{u_iu_j}
+\sum_{i,j,k=0}^mu_{i+1}u_{j+1}u_{k+1}\Lambda_{u_iu_ju_k}.
\end{gather*}
Now we collect coefficients of the highest-order jets appearing in the determining equation~\eqref{eq:DetEqForCharacteristics}.

We start with $u_{m+3}$.
This jet arises as a term in $-{\rm D}_t\Lambda$ and $u^3{\rm D}_x^3\Lambda$,
but it cancels in~\eqref{eq:DetEqForCharacteristics},
so the coefficient of $u_{m+3}$ is zero.

Next we collect coefficients at $u_{m+2}$.
This jet appears in terms $-{\rm D}_t\Lambda$, $9u^2u_x{\rm D}_x^2\Lambda$ and $u^3{\rm D}_x^3\Lambda$.
This yields the following equation:
\begin{gather}\label{eq:CoeffAtU_m+2}
(9-3m)u^2u_x\Lambda_{u_m}
+2u^3\Lambda_{xu_m}
+3u^3\sum_{j=0}^mu_{j+1}\Lambda_{u_mu_j}=0
\end{gather}
Splitting the condition~\eqref{eq:CoeffAtU_m+2}
results in the system of constraints on $\Lambda$:
\begin{gather*}
\Lambda_{u_mu_j}=0,\quad
j=1,\dots,m,
\\
(2-m)\Lambda_{u_m}=u\Lambda_{u_mu},\quad
\Lambda_{xu_m}=0.
\end{gather*}
Integrating this system yields the following representation of $\Lambda$:
\begin{gather*}
\Lambda=\Lambda^1(t,u)u_m+\Lambda^0
\end{gather*}
where $\Lambda^0$ is a differential function such that $\ord\Lambda^0\leqslant m-1$.

Now, since $\Lambda^1$ is independent of $x$, we have that the single monomial $u_m$
arises only in the term $-{\rm D}_t\Lambda$
and its coefficient is $-\Lambda^1_t$.
This implies that $\Lambda^1$ is independent of $t$,
and along with the equation $(2-m)\Lambda_{u_m}=u\Lambda_{u_mu}$ we have
\begin{equation}\label{eq:CharactOrdM}
\Lambda=Cu^{2-m}u_m+\Lambda^0
\end{equation}
with $\ord\Lambda^0\leqslant m-1$.
Passing to the quotient space modulo the subspace $\mathscr C_{m-1}$,
we observe that the space $\mathscr C_{[m]}$ is spanned precisely by the image of the element $\Lambda$ of the form~\eqref{eq:CharactOrdM}.
Thus, $\dim\mathscr C_{[m]}\leqslant 1$.
\end{proof}

Now, recalling the action of the recursion operator $\mathcal R$ on the space of characteristics,
we obtain the characterization of the space of characteristics of the Harry Dym equation~\eqref{eq:HD},
and thus, the exhaustive description of its conservation laws.

\begin{theorem}\label{thm:ConsLaws}
The space $\mathscr C$ of characteristics of the Harry Dym equation~\eqref{eq:HD} is spanned by
\[
\mathcal R^k(\Lambda^1),\quad k\in\mathbb N\cup{0},
\]
together with characteristics
\[
\Lambda^2,\quad\Lambda^3,\quad\Lambda^4,
\]
defined in \eqref{eq:LowOrderChar}.
\end{theorem}

\begin{proof}
By Proposition~\ref{prop:DimOfCharacteristics}, we have that $\dim\mathscr C_{[2n]}\leqslant 1$ for any $n\in\mathbb N$.
Since order of $\mathcal R^n(\Lambda^1)$ is $2n$, we obtain 
\[
\mathscr C_{2n}=\langle\mathcal R^n(\Lambda^1)\rangle\oplus\mathscr C_{2n-2},\quad
n\in\mathbb N.
\]
Recalling that the space of zero-degree characteristics $\mathscr C_0$ is the span $\langle\Lambda^1,\Lambda^2,\Lambda^3,\Lambda^4\rangle$
completes the proof.
\end{proof}

\section{Conclusion}\label{sec:Conclusion}

The primary motivation for this paper was the complete and exhaustive classification
of discrete symmetries of the Harry Dym equation~\eqref{eq:HD}.
Such classifications for partial differential equations
are usually complicated and challenging.
For example, for the (1+1)-dimensional heat equation $u_t=u_{xx}$,
the involution reversing the sign of the spatial variable, $(t,x,u)\mapsto(t,-x,u)$,
was long considered to be a discrete symmetry.
Only techniques based on the Iwasawa decomposition of ${\rm sl}(2,\mathbb R)$
allowed~\cite{kova2023b} to prove that this involution
belongs to a one-parameter subgroup of the point symmetry pseudogroup
of the heat equation.

To resolve the discrepancy in the description of discrete symmetries of~\eqref{eq:HD},
we computed the complete point symmetry pseudogroup $G$ of~\eqref{eq:HD}
and rigorously studied its structure.
To find $G$, we used Hydon's automorphism-based version of the algebraic method.
This approach relied on an explicit description of the automorphism group
${\rm Aut}(\mathfrak g)$ of the maximal Lie invariance algebra $\mathfrak g$ of~\eqref{eq:HD},
which is isomorphic to the Lie algebra ${\rm sl}(2,\mathbb R)\oplus A_{2.1}$.
In Section~\ref{sec:MLIA}, we have shown that ${\rm Aut}(\mathfrak g)$ is isomorphic to
the direct product ${\rm PSL}^{\pm}(2,\mathbb R)\times{\rm A}(1,\mathbb R)$.
This implies that the quotient ${\rm Aut}(\mathfrak g)/{\rm Aut}(\mathfrak g)^\circ$
of ${\rm Aut}(\mathfrak g)$ by its identity component ${\rm Aut}(\mathfrak g)^\circ$
is isomorphic to the Klein four-group $\mathbb Z_2^2$;
that is, there are only two independent discrete automorphisms of the abstract Lie algebra ${\rm sl}(2,\mathbb R)\oplus A_{2.1}$.

The pseudogroup $G$ is presented in Theorem~\ref{thm:PSG_HD}.
After modifying the composition of transformations in $G$
by extending their domains of definition to natural ones (following~\cite{kova2023a,kova2023b,kova2024a}),
we have shown that the resulting group is also isomorphic to ${\rm PSL}^{\pm}(2,\mathbb R)\times{\rm A}(1,\mathbb R)$.
We have thereby established in Corollary~\ref{cor:DiscreteSyms} that the Harry Dym equation
admits only two independent discrete symmetries:
the involutions
$\mathscr I':=(t,x,u)\mapsto(-t,x,-u)$ and
$\mathscr J':=(t,x,u)\mapsto(t,-x,-u)$.

Section~\ref{sec:subalgebras} is devoted to classifying Lie subalgebras of~$\mathfrak g$
of all possible dimensions under two equivalence relations:
one arising from the action of the identity component $G^\circ$ of $G$
(which is equivalent to the action of inner automorphisms ${\rm Inn}(\mathfrak g)$ of $\mathfrak g$)
and the other arising from the action of the full group $G$.
Given the structure of $G$, the latter coincides with the action of ${\rm Aut}(\mathfrak g)$.
The results of this section are presented in Theorem~\ref{thm:SubalgebrasUpToInn}
and Corollary~\ref{cor:GIneqSubalgebras}.

Using the list of one-dimensional $G$-inequivalent subalgebras of $\mathfrak g$,
in Section~\ref{sec:Reductions} we have constructed Lie reductions of the Harry Dym equation~\eqref{eq:HD}
to nonlinear third-order ordinary differential equations.
We integrated the reduced equations
and presented exact invariant solutions of~\eqref{eq:HD} in parametric form,
some of which involve Airy functions and elliptic integrals.

We concluded our study by revisiting the conservation laws for equation~\eqref{eq:HD}.
It is well known that the Harry Dym equation is integrable,
possessing a bi-Hamiltonian structure and a nonlocal recursion operator.
The recursion operator was used to construct an infinite hierarchy of conservation laws for~\eqref{eq:HD},
which in turn confirms its integrability.
Other conservation laws---those with zero-order characteristics outside this hierarchy---were also known,
but the literature on the subject has lacked a proof that no other conservation laws exist.
In Section~\ref{sec:ConsLaws}, we have filled this gap:
Theorem~\ref{thm:ConsLaws} provides an exhaustive description of the
characteristics of conservation laws for the Harry Dym equation~\eqref{eq:HD},
showing that no conservation laws exist beyond the infinite hierarchy generated by the recursion operator
and those with zero-order characteristics.

This paper essentially completes the classical Lie symmetry analysis of the Harry Dym equation~\eqref{eq:HD}.
Next steps include studying higher (or generalized) symmetries and carrying out generalized reductions,
as well as investigating conditional symmetries~\cite[Chapter~5]{fush1993A},
applying the method of differential constraints~\cite{olve1994a},
and the ansatz method~\cite{fush1995a}.
It will also be worthwhile to investigate analytical properties 
and physical relevance of the solution families
constructed in Section~\ref{sec:Reductions}.

\section*{Acknowledgments}
The author is grateful to Roman O. Popovych for valuable discussions.
This research was supported by the AARMS Postdoctoral Fellowship grant.
The author also expresses his gratitude to the Mathematical Institute at the Silesian University in Opava
for their hospitality during his stay.

\end{document}